\documentclass[a4paper,fleqn]{cas-sc}

\IfFileExists{stix.sty}{}{\usepackage{lmodern}}
\ifdefined\pdfminorversion
  \ifnum\pdfminorversion<7 \pdfminorversion=7\relax\fi
\fi
\usepackage{tabularx,placeins}
\usepackage{algorithm,algorithmic}
\usepackage{subcaption}
\usepackage[numbers,sort&compress]{natbib}
\hypersetup{hidelinks,hypertexnames=false}

\ExplSyntaxOn
\cs_new_eq:NN \collision_paper_printorcid: \printorcid
\RenewDocumentCommand \printorcid {}
  { \seq_if_empty:NF \g_stm_orcid_seq { \collision_paper_printorcid: } }
\AddToHook{env/keywords/after}{\box_set_wd:Nn \g_stm_key_box {0pt}}
\ExplSyntaxOff

\begin{document}
\shorttitle{Collision-Aware Multi-UAV Coordination}
\shortauthors{Linshun Liu et al.}
\title[mode=title]{How Collision-Aware Multi-UAV Coordination Influences Operational Performance}

\author[1]{Linshun Liu}
\author[1]{Chuhao Qin}

\author[1,2]{Evangelos Pournaras}
\cormark[1]
\ead{E.Pournaras@leeds.ac.uk}

\cortext[cor1]{Corresponding author}

\affiliation[1]{
    organization={School of Computer Science, University of Leeds},
    addressline={Woodhouse Lane},
    city={Leeds},
    postcode={LS2 9JT},
    country={United Kingdom}
}

\affiliation[2]{
    organization={School of Energy Systems, LUT University},
    addressline={P.O. Box 20},
    city={Lappeenranta},
    postcode={FI-53851},
    country={Finland}
}

\begin{abstract}
Decentralized task allocation before takeoff is vital for multi-UAV sensing missions such as traffic monitoring. Using local computation and limited communication, the UAVs coordinate which locations each UAV visits and how long it spends sensing at each location. This becomes challenging when hundreds of UAVs operate across a large area over many time slots. Existing approaches leave collision avoidance to reactive detours during flight. These detours can significantly reduce sensing efficiency under the same energy budget, particularly when a high number of UAVs converge on the same area. To address this challenge, we propose Decentralized Energy- and Collision-Aware Coordination for UAVs (DECC-UAV), a novel framework that integrates collision awareness into decentralized task allocation to mitigate the adverse effects of in-flight collision avoidance on sensing performance. Each UAV autonomously generates multiple alternative routes that record its position in each time slot and coordinates with other UAVs through decentralized collective learning to select a route. The key innovation is to match the aggregate spatial and temporal occupancy of the selected routes to sensing requirements, allowing UAVs to jointly address sensing demand and collision risk during task allocation. Experiments with 128 UAVs show that our approach decreases potential collisions by 69.1\% and energy consumption by 16.9\% compared with a baseline without collision awareness, with a reduction of only 2.7\% in sensing efficiency. This novel finding also applies to the outdoor field experiment with 4 real UAVs, which shows that collision-aware multi-UAV coordination can improve safety and reduce energy use at a small cost to sensing efficiency.
\end{abstract}
\maketitle
\hypersetup{
  pdfauthor={Linshun Liu, Chuhao Qin, Evangelos Pournaras},
  pdfsubject={Transportation Research Part C: Emerging Technologies}
}

\section{Introduction}
An unmanned aerial vehicle (UAV) swarm consists of multiple aerial vehicles that cooperate to accomplish a shared mission. Their mobility, flexible deployment, and distributed sensing capabilities make UAV swarms well suited to traffic monitoring, emergency response, environmental inspection, and other urban sensing applications~\cite{zhou2020uav,yanmaz2018drone,butilua2022urban}. As these applications cover larger areas and involve more UAVs, effective task allocation requires decisions about which sensing tasks each UAV performs, when it performs them, and how it travels between sensing locations. These decisions also affect flight safety, as UAVs assigned to different sensing locations may cross paths at the same time. Centralized approaches to UAV task allocation include particle swarm optimization, genetic algorithms, and ant colony optimization~\cite{gao2018multi,wu2021multi,perez2018ant}. A central controller can use global mission information, but its communication and computation costs can grow substantially with the size of the swarm. If the controller fails, task allocation may stop.

\begin{figure}[pos=!t]
  \centering
  \includegraphics[width=0.7\linewidth]{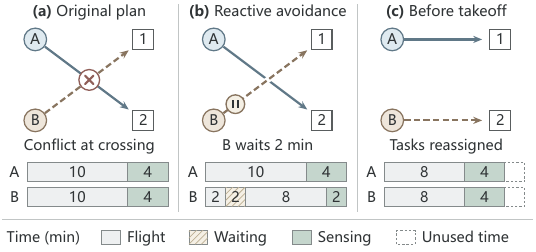}
  \caption{Illustrative schedules for two UAVs with 14 minutes available and four minutes of sensing required at each site. (a) Without collision awareness, A and B would reach the crossing together. (b) B waits for A to pass and has only two minutes left at site~1. (c) Reassigning the sites before takeoff allows both UAVs to finish with two minutes to spare.}
  \label{fig:toy_collision_aware}
\end{figure}

These limitations motivate decentralized task allocation, in which UAVs coordinate through local computation and limited information exchange~\cite{alighanbari2006robust,choi2009cbba,patel2020decentralized,chen2022consensus}. In decentralized sensing, each UAV can generate several routes within its battery budget and share a summary of the sensing it can provide without disclosing every route. Recent work~\cite{QIN2023104387} has used decentralized collective learning to select sensing plans efficiently by exchanging these summaries along a communication tree, with hundreds to 1,000 UAV dispatches. Their method selects plans by comparing the total sensing contribution at each site with the required amount. In Fig.~\ref{fig:toy_collision_aware}(a), for example, the plan of UAV $A$ contributes four minutes of sensing at site 2, while UAV B’s plan contributes four minutes at site 1. These contributions meet the sensing requirements at both sites, but the summaries of both plans omit when the two UAVs pass through the crossing on their way to those sites, leading to a potential collision. 

When a potential collision is detected during flight, reactive collision avoidance allows UAVs to wait, change the altitude, or take a detour~\cite{van2008reciprocal,alonso2015collision}. However, these methods not only increase flight time and energy use, but leave less time for sensing~\cite{sun2027capacity,qin2024m}. In Fig.~\ref{fig:toy_collision_aware}(b), UAV~B waits two minutes for UAV~A to pass. This resolves the conflict but leaves B with only two of the four minutes required for sensing at site 1, reducing the sensing efficiency. Rather, if UAVs identify the potential collision before takeoff, as shown in Fig.~\ref{fig:toy_collision_aware}(c), they can swap their assigned sites, removing the crossing and shortening both flights from ten to eight minutes. Therefore, accounting for collision risk during task allocation prevents the potential collision and preserves sensing time that will be lost if the conflict are handled in flight. This raises the central question of this work: \textit{How to design collision-awareness in multi-UAV coordination to reduce collision risk, while improving sensing performance?}

To answer this question, we introduce \emph{DECC-UAV}, a decentralized method for selecting sensing routes that accounts for potential collisions before takeoff. It builds on the decentralized collective learning~\cite{QIN2023104387} by changing the information used to select routes. Each UAV generates several candidate routes within its battery budget. For each route, it records which cell it will occupy in each time slot, both while flying between sites and while hovering. Combining the two records gives a count of two at the crossing, making the potential collision visible during route selection. The method compares these counts with the sensing target for each cell and time slot. The target is one if sensing is scheduled and zero otherwise, so both a missed sensing slot and simultaneous occupancy increase the mismatch. Then, the UAVs exchange combined counts through a communication tree and use feedback on the overall mismatch to decide whether to keep or revise their route choices locally. This process selects one route per UAV before takeoff, favoring combinations that meet sensing demand and reduce potential collisions.

Our main contributions and findings are as follows:
\begin{itemize}

    \item We integrate collision awareness into decentralized task allocation for multi-UAV sensing. \emph{DECC-UAV} considers where UAVs travel between sensing sites as well as where they hover. This allows the swarm to reduce potential collision risk before takeoff without sharing individual routes.

    \item We provide new insight into how collision-aware coordination affects safety and operational performance, i.e., reducing potential collision risk can also save energy at a small cost to sensing efficiency. Furthermore, according to the ablation results, collision-aware coordination can complement in-flight collision avoidance such as artificial potential field, as fewer potential collisions remain when both methods are applied.

   \item We develop a deployment procedure for testing \emph{DECC-UAV} on real UAVs using the DJI FlightHub~2 platform. Outdoor experiments with both \emph{DECC-UAV} and the baseline are conducted to collect flight trajectories, sensing data and battery records in order to compare their safety, sensing efficiency and energy consumption.

\end{itemize}

\section{Related Work}

Research related to this study can be grouped into three areas:
UAV task allocation, collision avoidance, and safety evaluation
in UAV experiments. The goal of this review is to examine how
existing methods account for collision risk during task allocation
and flight, and how they evaluate the effects of collision
avoidance on sensing efficiency and energy consumption.

\begin{table}[pos=!t]
\small
\centering
\setlength{\tabcolsep}{3pt}
\renewcommand{\arraystretch}{1.22}
\caption{Comparison of the capabilities considered by existing methods.}
\label{tab:comparison}
\newcommand{\tabyes}{$\checkmark$}
\newcommand{\tabno}{$\times$}
\begin{tabularx}{\textwidth}{@{}
>{\raggedright\arraybackslash}X
*{4}{>{\centering\arraybackslash}p{0.135\textwidth}}
>{\centering\arraybackslash}p{0.185\textwidth}
@{}}
\toprule
\textbf{References} &
\textbf{Sensing efficiency} &
\textbf{Energy awareness} &
\textbf{Scalability} &
\textbf{Collision-aware} &
\textbf{Outdoor multi-UAV sensing experiments} \\
\midrule
\cite{gao2018multi,wu2021multi,perez2018ant,turpin2014capt,honig2018trajectory}
& \tabyes & \tabno & \tabno & \tabno & \tabno \\

\cite{alighanbari2006robust,choi2009cbba,chen2022consensus}
& \tabno & \tabno & \tabno & \tabno & \tabno \\

\cite{pournaras2018decentralized}
& \tabno & \tabno & \tabno & \tabno & \tabno \\

\cite{stern2019multi,sharon2015cbs,cap2015prioritized,sartoretti2019primal}
& \tabno & \tabno & \tabno & \tabyes & \tabno \\

\cite{van2008reciprocal,alonso2015collision,dentler2019collision}
& \tabno & \tabno & \tabno & \tabyes & \tabno \\

\cite{luis2019dmpc,tordesillas2022mader,zhou2021egoswarm}
& \tabno & \tabno & \tabno & \tabyes & \tabno \\

\cite{long2018drl,qie2019joint,kong2024multi}
& \tabyes & \tabno & \tabno & \tabyes & \tabno \\

\cite{QIN2023104387}
& \tabyes & \tabyes & \tabyes & \tabno & \tabno \\
\midrule
\textbf{DECC-UAV}
& \tabyes & \tabyes & \tabyes & \tabyes & \tabyes \\
\bottomrule
\end{tabularx}
\par\smallskip
\parbox{\textwidth}{\footnotesize \tabyes: capability addressed or evaluated by at least one cited study; \tabno: no cited study meets the corresponding criterion. For scalability, a check requires a reported evaluation with 100 or more UAVs. Outdoor multi-UAV sensing experiments require a physical deployment of multiple UAVs performing coordinated sensing tasks outdoors, with sensing performance evaluated using field data.}
\end{table}

\subsection{Task Assignment and Decentralized Coordination}

UAV sensing missions are commonly formulated as task assignment, routing, or coverage problems~\cite{gerkey2004formal,korsah2013taxonomy,galceran2013coverage}. Centralized methods use global mission information to assign tasks and plan routes~\cite{gao2018multi,wu2021multi,perez2018ant}. As the swarm grows, a central controller must process information from more UAVs. Decentralized methods distribute these decisions through negotiation, auctions, consensus, or collective learning~\cite{dias2006market,alighanbari2006robust,choi2009cbba,chen2022consensus,pournaras2018decentralized}.

Several studies consider safety when assigning goals. Turpin et al.~\cite{turpin2014capt} jointly assign robots to goals and generate collision-free trajectories. H{\"o}nig et al.~\cite{honig2018trajectory} plan trajectories both when each robot has a fixed goal and when robots can exchange goals. Qie et al.~\cite{qie2019joint} and Kong et al.~\cite{kong2024multi} use reinforcement learning to choose targets and paths together while accounting for collisions. In urban air mobility, Du et al.~\cite{du2025uam} also consider individual mission preferences when coordinating flight plans to maintain safe separation between aircraft.

In a sensing mission, reaching a site does not by itself complete the task. A busy junction may require several minutes of observation, and different UAVs can contribute at different times. Qin and Pournaras~\cite{QIN2023104387} coordinate how much sensing each UAV provides at each site within its battery budget. Two sets of routes can provide the same amount of sensing at every site yet differ in how often UAVs meet in transit. To distinguish these routes during task allocation, the swarm needs to account for where each UAV will be while it travels between sites.

\subsection{Collision Avoidance Algorithms}

During planning, a method can resolve conflicts by changing where or when a UAV moves~\cite{huang2019collisionreview,yasin2020collisionreview}. Examples include conflict-based search, prioritized planning, and distributed trajectory optimization~\cite{stern2019multi,sharon2015cbs,cap2015prioritized,luis2019dmpc,tordesillas2022mader}. Pant et al.~\cite{pant2021fads} incorporate safety requirements into trajectory planning so that UAVs maintain safe separation while meeting the spatial and temporal
requirements of their missions. During flight, artificial potential fields, velocity obstacles, and reciprocal avoidance methods adjust motion as a conflict develops~\cite{van2008reciprocal,alonso2015collision,dentler2019collision}. Learning can support both pathfinding~\cite{sartoretti2019primal} and local avoidance~\cite{long2018drl}.

When several UAVs need the same airspace, the choice of maneuver can affect the sensing mission. In the M-SET experiments, UAVs waiting for an occupied destination continued sensing their current cell. Some cells consequently received more sensing than required and others too little. Potential field avoidance reduced sensing mismatch by about $22\%$ relative to the waiting-based scheduler, but the extra flight time increased energy use compared with flights without avoidance~\cite{qin2024m}. These costs give the swarm a reason to anticipate conflicts when it can still change the assignment.

\subsection{Safety Evaluation in UAV Experiments}

Indoor testbeds use motion capture to track UAVs during repeatable flight experiments~\cite{michael2010grasp,preiss2017crazyswarm,luis2019dmpc}. For example, H{\"o}nig et al.~\cite{honig2018trajectory} evaluated trajectory planning with up to 200 robots in simulation and flew 32 quadrotors in a physical experiment. The simulation tested how many trajectories the planner could coordinate. The flight experiment tested whether vehicles could follow those trajectories in a shared space. Chen et al.~\cite{chen2026sandbox} developed a scaled
testbed to assess how closely UAVs follow planned trajectories
and how much separation they maintain during flight.

Outdoor studies have examined flocking, navigation, and collision avoidance under conditions that include wind, communication delays, and localization uncertainty~\cite{vasarhelyi2018flocking,wang2019coordinated,zhou2021egoswarm}. For sensing missions, a safety evaluation also needs to establish how changes in flight affect the data collected. This calls for comparing the positions of UAVs at matching times and checking how much sensing they complete and how much energy they use.

\subsection{Summary and Comparison}

Table~\ref{tab:comparison} highlights a distinction between reaching a site safely and meeting its sensing demand. Joint assignment and path planning methods can change which UAV visits a target to avoid a conflict~\cite{turpin2014capt,qie2019joint,kong2024multi}. The energy-aware method of Qin and Pournaras~\cite{QIN2023104387} allocates sensing time across sites within each UAV's battery budget. Yet a UAV that must wait for another to pass may lose time at its assigned site~\cite{qin2024m}. \emph{DECC-UAV} accounts for this risk when selecting sensing plans. It considers where UAVs will fly and hover, so even routes to different sites can incur a penalty if they bring UAVs together in transit. We compare \emph{DECC-UAV} and the energy-aware baseline with 128 UAVs in experiments using the same in-flight avoidance algorithm to assess how this choice affects collision risk, sensing efficiency, and energy use. Beyond the energy-aware coordination framework of Qin and Pournaras~\cite{QIN2023104387}, this work investigates how collision-aware task allocation affects flight safety, sensing efficiency, and energy consumption. It further extends the evaluation to outdoor multi-UAV sensing missions, providing experimental evidence of the practical applicability of the proposed framework under real-world operating conditions.

\section{System Model}
\label{System Model}

\begin{figure}[pos=!t]
    \centering
    \includegraphics[width=1.0\linewidth]{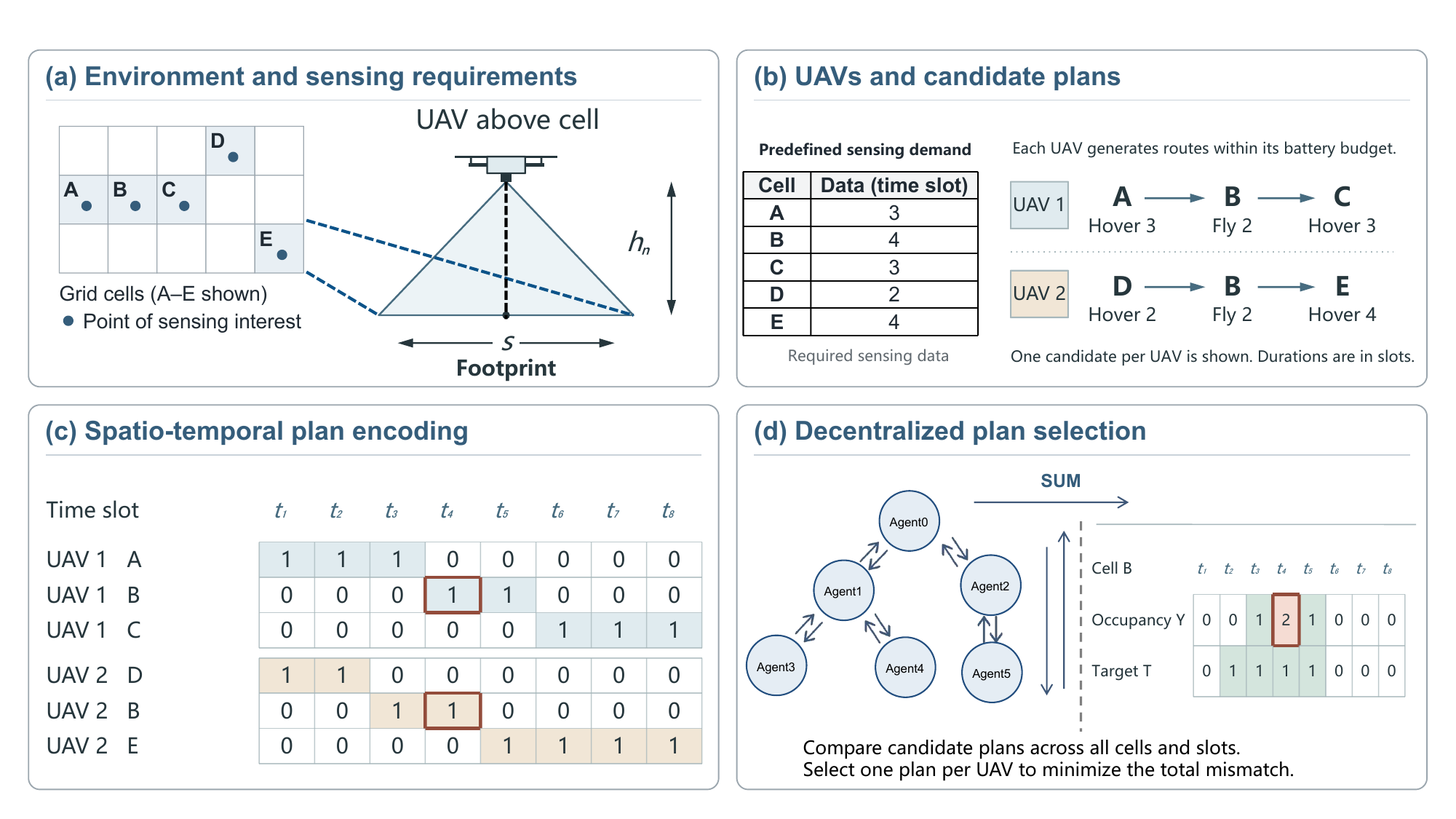}
    \caption{From sensing requirements to decentralized plan selection. (a) The grid and the camera footprint of a UAV hovering over a cell. (b) Sensing demand in time slots and one candidate plan per UAV. (c) The cells occupied by each UAV over eight slots. (d) The tree illustrates communication in a larger swarm. The table compares the combined occupancy of cell~B by the two UAVs in~(c) with the target. Both occupy B in slot~4.}
    \label{fig:workflow}
\end{figure}

This section presents the system model of \emph{DECC-UAV}. The model defines the mission area, time horizon, and sensing requirements. Each candidate plan specifies where and when a UAV flies or hovers. The task allocation problem is to select one plan per UAV so that the swarm meets sensing demand and reduces collision risk within individual battery budgets. Table~\ref{tab:notation} summarizes the notation.

\subsection{Scenario Definition and Sensing Requirements}
\label{System Model Workflow}

\subsubsection{Mission Area}
As illustrated in Fig.~\ref{fig:workflow}(a), the mission area is represented as a two-dimensional grid of sensing cells. Each cell is indexed by $m\in\mathcal{M}$ and represents a physical region where a UAV can perform sensing while hovering above the cell center. The grid cell side length $s$ is chosen according to the required sensing resolution and the ground area covered by the camera at the selected flight altitude. Fig.~\ref{fig:workflow}(a) shows how the camera's field of view covers a grid cell when the UAV hovers above the cell's center. For a UAV flying at altitude $h_n$ with horizontal and vertical camera field of view angles $\theta_x$ and $\theta_y$, the ground footprint is approximately $2h_n\tan(\theta_x/2)$ by $2h_n\tan(\theta_y/2)$. In practice, the cell width $s$ must not exceed the shorter side of this footprint for the camera to cover the entire cell from a single hovering position.

\subsubsection{Time Horizon}
The mission time horizon is divided into discrete time slots $\mathcal{T}=\{1,2,\dots,H\}$ with a slot duration of $\Delta t$. The time slot length is selected together with the grid resolution. For UAV~$n$ flying at speed $v_n$, the slot duration $\Delta t$ satisfies $v_n\Delta t\leq s$. This limits travel between successive position updates to one cell width. This allows the system to identify almost all potential collisions, provided that the time slots are sufficiently small.

\subsubsection{Sensing Demand}
The spatial sensing demand is denoted by $T_m$ for each cell $m$. It specifies how many sensing slots the cell requires over the mission. It does not impose a deadline. For example, a busy traffic junction may require more sensing slots than a residential block. If the application specifies time windows, the target $T_{m,t}$ can indicate the required slots. Otherwise, \emph{DECC-UAV} assigns the $T_m$ slots according to the rule in Section~\ref{sec:Plan Generation}. The resulting target allows a direct comparison of demand and UAV occupancy in each time slot.

\subsubsection{Sensing Assumptions}
\label{sec:sensing_assumptions}
The evaluation of sensing performance relies on two assumptions. \emph{Mission-wide accumulation.} All sensing slots contribute equally to the mission total, even when they are not consecutive. For example, a traffic survey that requires ten minutes of observation over a thirty-minute period can use ten minutes collected early or late in that period. \emph{Motion-state equivalence.} The model assumes that sensors collect data during both flight and hovering. The flight altitude, usable sensor footprint, and grid resolution are assumed to provide full coverage of the occupied cell throughout each slot. The configured flight speed and acquisition settings are assumed to maintain the same usable-data quality in both motion states, while a fixed acquisition rate yields the same data quantity per slot of duration $\Delta t$. Thus, each occupied slot contributes one sensing unit, whether the UAV is flying or hovering. A brief flyover meets the demand in cell $m$ only if the total number of sensing slots reaches $T_m$. Motion-induced quality loss and incomplete cell coverage are not modeled, so this accounting convention does not establish physical sensing equivalence under arbitrary flight conditions. Flight and hovering energy costs remain distinct.

\subsection{Candidate Plans and Occupancy Representation}

Before decentralized coordination, the system generates alternative routes and sensing schedules for each UAV $n\in\mathcal{N}$ based on the predefined sensing requirements and its battery budget. With several alternatives, the UAVs can select a combination of plans that meets more of the overall sensing demand. Each alternative is then encoded as a binary spatio-temporal plan: a value of 1 indicates that the UAV occupies a given cell at a given time slot, either in flight or while hovering, and 0 indicates that it does not. These encoded plans form the candidate plan library $\mathcal{P}_n$ for UAV $n$. The generation and encoding procedures are detailed in Section~\ref{sec:design}. Fig.~\ref{fig:workflow}(b) and (c) show how a route becomes a sequence of occupied cells.

\begin{equation}
 b_{n,m,t}(p)=
 \begin{cases}
 1, & \text{if UAV } n \text{ occupies cell } m \text{ at slot } t,\\
 0, & \text{otherwise.}
 \end{cases}
\end{equation}
Occupancy includes both hovering for sensing and transition through a cell. To distinguish collision types, \emph{DECC-UAV} also records an auxiliary state $a_{n,m,t}(p)\in\{0,\mathrm{F},\mathrm{H}\}$, where $\mathrm{F}$ denotes flight transition and $\mathrm{H}$ denotes hovering. Thus, potential collisions are classified as flight--flight, flight--hover, or hover--hover.

Let $\mathbf{z}$ be the vector of binary plan choices $z_{n,p}$. An entry equals one if UAV~$n$ selects plan $p$ and zero otherwise. The aggregate occupancy of cell $m$ in slot $t$ is
\begin{equation}\label{eq:aggregate_occupancy}
Y_{m,t}=\sum_{n\in\mathcal{N}}\sum_{p\in\mathcal{P}_n} b_{n,m,t}(p)z_{n,p}.
\end{equation}
The quantity $Y_{m,t}$ therefore counts the UAVs occupying cell $m$ at time slot $t$ and indicates a potential collision if two or more UAVs occupy the cell. In Fig.~\ref{fig:workflow}(d), both UAVs occupy cell~B in slot~4.

\begin{table}[pos=!tbp]
\centering
\caption{Notation summary.}
\label{tab:notation}
\linespread{1}\footnotesize
\begin{tabularx}{\linewidth}{@{} l >{\raggedright\arraybackslash}X @{}}
\toprule
\textbf{Symbol} & \textbf{Meaning} \\
\midrule
$n, \mathcal{N}$ & UAV index; set of UAVs \\
$m, \mathcal{M}$ & Cell index; set of sensing cells \\
$t, \mathcal{T}$ & Time slot index; set of mission time slots \\
$H, \Delta t$ & Number of mission time slots; duration of one slot \\
$h_n, v_n$ & Flight altitude and nominal ground speed of UAV $n$ \\
$\theta_x, \theta_y$ & Horizontal and vertical camera field of view angles \\
$s$ & Side length of one grid cell \\
$T_m, T_{m,t}$ & Total sensing demand in cell $m$; spatio-temporal target \\
$T$ & Cell sensing demand label in the outdoor target map \\
$T_m^{\mathrm{r}}$ & Remaining sensing demand in cell $m$ \\
$\mathcal{M}_{\mathrm{a}}$ & Cells available for the next route selection \\
$p, \mathcal{P}_n$ & Candidate plan; candidate plan library of UAV $n$ \\
$p_n, p_n^*$ & Selected plan; final selected plan of UAV $n$ \\
$\mathcal{R}_n^p, \mathcal{R}$ & Route of plan $p$ for UAV $n$; temporary route \\
$\mathcal{H}_n^p$ & Hovering schedule of plan $p$ for UAV $n$ \\
$i, m_i$ & Route position index; cell at position $i$ \\
$L, L_n$ & Number of cells in a route; visit count upper bound for UAV $n$ \\
$k, K$ & Route generation trial index; maximum number of trials \\
$d(\cdot,\cdot)$ & Travel distance between two cells \\
$b_{n,m,t}(p)$ & Binary occupancy of cell $m$ at slot $t$ by UAV $n$ under plan $p$ \\
$a_{n,m,t}(p)$ & Flight, hovering, or no occupancy state \\
$\mathrm{F}, \mathrm{H}$ & Flight and hovering state labels \\
$Y, Y_{m,t}, Y^*_{m,t}$ & Aggregate occupancy matrix; its entry; final entry after plan selection \\
$z_{n,p}, \mathbf{z}$ & Binary plan selection variable; vector of these variables \\
$E_n(p)$ & Energy required by candidate plan $p$ \\
$E_n^{\mathrm{b}}, E_n^{\mathrm{u}}$ & Battery energy budget; energy required by the selected plan \\
$P_n^{\mathrm{f}}, P_n^{\mathrm{h}}$ & Flight and hovering power of UAV $n$ \\
$\tau_n^{\mathrm{f}}(p), \tau_n^{\mathrm{h}}(p)$ & Total flight and hovering duration of plan $p$ \\
$\tau_{n,m}^{\mathrm{h}}(p)$ & Hovering duration in cell $m$ under plan $p$ \\
$\alpha$ & Conversion factor from sensing demand to hovering duration \\
$J, f$ & Sensing mismatch expressed in terms of plan selections and aggregate occupancy, respectively \\
$y_m$ & Amount of sensing performed in cell $m$ \\
$\eta$ & Sensing efficiency \\
$R$ & Potential collision risk \\
$S_{\mathrm{agg}}$ & Aggregate score before scaling for display \\
$\bar{E}$ & Mean energy required by the selected plans, normalized by battery budgets \\
$j, I$ & EPOS iteration index; maximum number of iterations \\
$\tilde{p}_n^{(j)}$ & Tentative plan of UAV $n$ at iteration $j$ \\
$\tilde{Y}_n^{(j)}$ & Tentative aggregate response available to UAV $n$ at iteration $j$ \\
$\Delta b_n(p)$ & Aggregate occupancy change caused by selecting plan $p$ \\
\bottomrule
\end{tabularx}
\end{table}

\subsection{Problem Statement}

The objective is to select one feasible plan per UAV so that the swarm fulfills the cumulative sensing demand while reducing simultaneous occupancy that may cause collisions and respecting energy limits. For each cell and time slot, the target $T_{m,t}$ indicates whether sensing is requested. The objective function $J(\mathbf{z})$ sums the squared differences between the number of UAVs present and the target over all cells and time slots.
\begin{equation}\label{eq:rss_objective}
J(\mathbf{z})=
\sum_{m \in \mathcal{M}} \sum_{t \in \mathcal{T}}
\left(
\sum_{n \in \mathcal{N}} \sum_{p \in \mathcal{P}_n} b_{n,m,t}(p) z_{n,p} - T_{m,t}
\right)^2.
\end{equation}
Because the target matrix is binary, $T_{m,t}\in\{0,1\}$, repeated occupancy of the same cell at the same time produces $Y_{m,t}>1$ and directly increases the squared mismatch. Minimizing this mismatch encourages UAVs to meet the sensing target while avoiding simultaneous visits that could lead to collisions.

\begin{samepage}
The selection problem is formulated as
\begin{equation}\label{eq:planning_objective}
\min_{\mathbf{z}}\quad J(\mathbf{z}),
\end{equation}
subject to
\begin{equation}\label{eq:plan_selection}
\sum_{p \in \mathcal{P}_n} z_{n,p} = 1,
\quad \forall n \in \mathcal{N},
\end{equation}
\begin{equation}\label{eq:energy_constraint}
\sum_{p \in \mathcal{P}_n} z_{n,p} E_n(p) \leq E_n^{\mathrm{b}},
\quad \forall n \in \mathcal{N}.
\end{equation}
\end{samepage}
The objective in~\eqref{eq:planning_objective} selects the plan combination that minimizes the mismatch between the aggregate UAV occupancy and the sensing target. Constraint~\eqref{eq:plan_selection} requires each UAV to select exactly one candidate plan, while constraint~\eqref{eq:energy_constraint} ensures that the selected plan does not exceed the battery budget of the UAV.

\section{Detailed System Design}\label{sec:design}

Section~\ref{System Model} defines the system model and outlines the overall coordination workflow. This section gives the implementation details of \emph{DECC-UAV}. The design has two stages. First, each UAV generates a set of routing plans that satisfy its battery budget. Second, each route is encoded into an occupancy matrix so that decentralized plan selection can assess sensing performance and potential collision risk in a common representation.

\subsection{Candidate Route Plan Generation}
\label{Path Planning and Energy Evaluation}

Each UAV first estimates how many sensing cells it can visit within one mission. The resulting upper bound $L_n$ limits the number of stops on a route to keep the UAV within its battery budget. The value of $L_n$ is computed from the UAV speed $v_n$, flight power $P_n^{\mathrm{f}}$, hovering power $P_n^{\mathrm{h}}$, and battery budget $E_n^{\mathrm{b}}$. A route is retained only if its estimated flight and hovering energy are feasible according to Appendix~\ref{appendix:energy}.

Algorithm~\ref{alg:route_construction} summarizes the path generation procedure. In each trial, the UAV randomly selects a starting cell near its base station and adds cells by balancing the remaining sensing demand against travel distance. Varying the starting cell gives the UAV several routes to choose from during decentralized plan selection.

\begin{algorithm}[!t]
\small
\caption{Greedy route construction for each UAV $n$}
\label{alg:route_construction}
\begin{algorithmic}[1]
\STATE Initialize candidate plan set $\mathcal{P}_n \gets \emptyset$
\FOR{each route generation trial $k = 1, \dots, K$}
    \STATE Determine the visit limit $L_n$ for UAV~$n$
    \STATE Randomly select $m_1$ from the sensing cells nearest to the base station
    \STATE Initialize route $\mathcal{R} \gets \langle m_1\rangle$
    \STATE Initialize the set of unvisited cells $\mathcal{M}_{\mathrm{a}}$ and remaining demand $T_m^{\mathrm{r}}$
    \FOR{$i = 1$ to $L_n-1$}
        \STATE Select the next cell $m_{i+1}$ using~\eqref{eq:greedy_selection}
        \STATE Append $m_{i+1}$ to $\mathcal{R}$
        \STATE Remove $m_{i+1}$ from $\mathcal{M}_{\mathrm{a}}$ and update $T_m^{\mathrm{r}}$
    \ENDFOR
    \STATE Form plan $p$ from route $\mathcal{R}$ and its hovering schedule (Appendix~\ref{appendix:energy})
    \IF{$E_n(p)\leq E_n^{\mathrm{b}}$}
        \STATE Add $p$ to $\mathcal{P}_n$
    \ENDIF
\ENDFOR
\STATE \textbf{return} $\mathcal{P}_n$
\end{algorithmic}
\end{algorithm}

During a path generation process, once the $i$th cell has been determined, the next cell is selected by
\begin{equation}\label{eq:greedy_selection}
m_{i+1} =
\arg\max_{m \in \mathcal{M}_{\mathrm{a}}}
\frac{T_m^{\mathrm{r}}}{d(m_i,m)} .
\end{equation}
The denominator is positive because $\mathcal{M}_{\mathrm{a}}$ excludes the current cell and previously visited cells. The criterion favors cells with high unsatisfied sensing demand while penalizing long travel distance. 

\subsection{Spatio-Temporal Plan and Target Encoding}
\label{sec:Plan Generation}

\subsubsection{Trajectory to Plan Representation}
A route alone only records the order of visited cells. Collision-aware coordination requires the time at which a UAV occupies each cell. Algorithm~\ref{alg:trajectory_encoding} shows how \emph{DECC-UAV} converts every route and hovering schedule into the binary occupancy matrix $b_{n,m,t}(p)$. Hovering and flying are treated uniformly in the binary matrix: an entry is activated whenever the UAV occupies the cell, regardless of whether it is hovering or flying. For example, UAV~1 flies through cell~B in slots~4 and~5 in Fig.~\ref{fig:workflow}(c). The auxiliary state $a_{n,m,t}(p)$ records whether the occupancy corresponds to hovering or flight, which is later used to distinguish collision types.

The transition encoding records the cells visited by each UAV during flight using the selected grid resolution and time slot duration. Potential collisions involving flight and hovering are identified through simultaneous occupancy of the same cell at a discrete time step. Two UAVs can exchange adjacent cells between consecutive updates. They may collide between updates even though they occupy different cells at both recorded times. The current representation misses this case.

\begin{algorithm}[!t]
\small
\caption{Spatio-temporal encoding of a candidate plan}
\label{alg:trajectory_encoding}
\begin{algorithmic}[1]
\STATE Input the route $\mathcal{R}_n^p$ and hovering schedule $\mathcal{H}_n^p$ of plan~$p$
\STATE Initialize $b_{n,m,t}(p)\gets0$ and $a_{n,m,t}(p)\gets0$ for all $(m,t)$
\FOR{each time slot $t \in \mathcal{T}$}
    \STATE Determine the position of UAV~$n$ in slot~$t$ from $\mathcal{R}_n^p$ and $\mathcal{H}_n^p$
    \IF{UAV $n$ is inside the sensing area}
        \STATE Identify the cell $m$ containing the UAV
        \STATE Set $b_{n,m,t}(p)\gets1$
        \STATE Set $a_{n,m,t}(p)\gets\mathrm{H}$ if hovering, otherwise $\mathrm{F}$
    \ENDIF
\ENDFOR
\STATE \textbf{return} $b_{n,m,t}(p)$ and $a_{n,m,t}(p)$ for all $(m,t)$
\end{algorithmic}
\end{algorithm}

\subsubsection{Sensing Target Representation}
The sensing demand $T_m$ is represented by a target $T_{m,t}$ for each cell and time slot, allowing the sensing requirements to be compared with the aggregate UAV occupancy. Here, $T_m$ denotes the total number of sensing slots required to fulfill the sensing requirement in cell $m$ over the mission, counting flight and hovering slots equally under the assumptions in Section~\ref{sec:sensing_assumptions}.

The mission duration is specified in advance according to the sensing objectives. Dividing this duration into slots of length $\Delta t$ determines the total number of slots, $H$. For an integer demand satisfying $0 \leq T_m \leq H$, the target is defined as
\begin{equation}\label{eq:target_matrix_normal}
T_{m,t} =
\begin{cases}
1, & 1 \leq t \leq T_m,\\
0, & T_m < t \leq H.
\end{cases}
\end{equation}
This assigns a value of 1 to exactly $T_m$ slots, so $\sum_{t=1}^{H} T_{m,t}=T_m$ and the total sensing demand remains unchanged. Placing these slots at the start of the mission favors early, consecutive visits during plan selection. Later observations still count equally toward sensing efficiency (Section~\ref{sec:metrics}). Two plans can therefore meet the same total demand but differ in how closely their visits match the target times.

During plan selection, the aggregate occupancy $Y_{m,t}$ is compared with $T_{m,t}$. Since each target entry is at most 1, simultaneous occupancy by multiple UAVs produces a larger mismatch penalty than occupancy by a single UAV. The target therefore also helps discourage plan combinations with potential collisions.

\subsection{Decentralized Plan Selection}

I-EPOS is a decentralized collective learning algorithm that enables agents to coordinate their local plan choices to improve one or more shared objectives~\cite{pilgerstorfer2017selfadaptive,pournaras2018decentralized,pournaras2020collective}. In \emph{DECC-UAV}, each UAV acts as an agent with a set of plans that meet its battery budget. I-EPOS coordinates these choices through aggregate occupancy information, allowing each UAV to keep its full candidate plans local. Here, the agents minimize the mismatch between aggregate occupancy and the sensing target in~\eqref{eq:rss_objective}.

As illustrated in Fig.~\ref{fig:workflow}(d), agents communicate through a tree. During bottom-up coordination, each parent combines the occupancy of its proposed plan with the aggregated occupancy received from its children. During top-down coordination, feedback determines whether agents adopt their proposed plans or retain their previous choices, based on the mismatch with the target. Repeating this process produces one selected plan per UAV. Since simultaneous occupancy increases the mismatch with the binary target, the same process also discourages potential collisions. The selection equations in Appendix~\ref{appendix:epos} show how each UAV evaluates a proposed plan.

The communication tree can also support self-organization and resilience to failures. When agents join, leave, or become unavailable, the tree can reorganize its communication links to restore connectivity and maintain coordination~\cite{pournaras2014adaptive}. The positions of agents within the tree also influence the information available to each agent during plan selection. Previous studies have shown that reorganizing these positions can improve the performance of decentralized collective learning~\cite{nikolic2019structural}. These properties are particularly relevant to UAV swarms, where communication availability and the number of participating UAVs may change during operation.

\section{Experimental Results}
\label{sec:experiment}

This section examines how efforts to minimize collision risk during decentralized task allocation affect safety, sensing efficiency, and energy consumption. The experiments compare \emph{DECC-UAV} with a state-of-the-art energy-aware sensing method~\cite{QIN2023104387}, which uses the same I-EPOS coordination framework but does not consider simultaneous UAV occupancy during plan selection. This provides a direct comparison of coordination with and without collision awareness within a common framework. Joint assignment and trajectory planning methods such as C-APT~\cite{turpin2014capt} would also change how UAVs are assigned to goals. Standalone path planning and collision avoidance methods address the execution of assigned tasks and therefore serve a different role in the evaluation. Both methods use the same sensing tasks and experimental conditions. The proportion of cells requiring sensing varies across scenarios to represent different demand distributions. The same artificial potential field (APF) controller then adjusts the routes selected by each method. A comparison of performance before and after adjustment shows how many potential collisions remain. Finally, outdoor experiments assess whether the selected plans can be executed by physical UAVs and whether the same trade-off between safety and sensing efficiency appears in the flight records.

\subsection{Experimental Setup}
\label{sec:setup}

The controlled experiments evaluate \emph{DECC-UAV} and the baseline proposed by Qin and Pournaras~\cite{QIN2023104387} using the parameters in Table~\ref{tab:exp_params}. Both methods use the same sensing requirements and experimental conditions to support a consistent comparison.

\begin{table}[pos=!t]
\centering
\caption{Main experimental parameters.}
\label{tab:exp_params}
\small
\renewcommand{\arraystretch}{1.07}
\begin{tabular*}{\linewidth}{@{\extracolsep{\fill}}ll@{}}
\toprule
\textbf{Parameter} & \textbf{Value} \\
\midrule
Map size & $1600 \times 1600$\,m \\
Grid size & $16 \times 16$ cells \\
Number of cells & 256 \\
Number of base stations & 4 \\
Number of UAVs & 128 \\
Mission horizon & 96 time slots \\
Candidate plans per UAV & 80 \\
Total sensing demand & 2400 slots \\
Coverage ratio & 0.3, 0.4, 0.5, 0.6, 0.7 \\
Runs per map and method & 10 \\
I-EPOS iterations & 40 \\
Demand allocation & Balanced random \\
\bottomrule
\end{tabular*}
\end{table}

\begin{figure}[pos=htbp]
\centering
\includegraphics[width=0.5\linewidth]{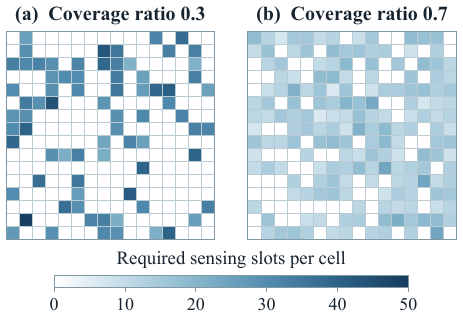}
\caption{Two demand maps with 2400 sensing slots each. Darker cells require more slots. White cells have no sensing demand.}
\label{fig:target_coverage_examples}
\end{figure}

The evaluation environment is a $1600\times1600$\,m urban sensing area divided into 256 cells, each with a side length of 100\,m. Following the sensing model in Section~\ref{System Model Workflow}, the cell size is chosen so that the camera can cover an entire cell from one hovering position at the selected flight altitude. The map size determines the geographical extent of the mission, while the cell size determines the spatial resolution of sensing and collision assessment. Both are fixed across methods to provide consistent evaluation conditions. Four base stations at the corners provide spatially separated departure and return points around the sensing area. Their locations affect the travel distance and energy required to reach sensing locations.

The total sensing requirement across all grid cells is fixed at 2400 sensing slots. Holding this total constant makes it possible to compare how the same workload is distributed over different numbers of cells. The coverage ratio denotes the proportion of cells with nonzero sensing demand and ranges from 0.3 to 0.7. Lower ratios concentrate the demand in fewer cells and may increase competition for the same sensing locations, whereas higher ratios distribute the demand more widely. For each ratio, the total demand is distributed among randomly selected cells. The remaining cells have zero demand. In Fig.~\ref{fig:target_coverage_examples}, the same 2400 sensing slots are distributed over 76 cells at a coverage ratio of 0.3 and 179 cells at 0.7. The baseline and \emph{DECC-UAV} use the same generated maps to ensure that they face the same tasks. The experiments included ten runs of each method per map to reduce dependence on a single stochastic run. For each coverage ratio, the reported performance is the mean across all maps and runs.

Each UAV generates 80 feasible candidate plans containing takeoff, flight transition, hovering, and return actions. The mission horizon contains 96 slots, and plan selection is performed for 40 decentralized coordination iterations using I-EPOS. Plan selection minimizes sensing mismatch only. The target for each cell and time slot is either zero or one. If two UAVs occupy the same cell in the same slot, their combined occupancy exceeds the target and increases the mismatch. This discourages plans with potential collisions. Because potential collisions may remain, the evaluation also covers collision avoidance during execution.

\subsection{Evaluation Metrics}
\label{sec:metrics}

This study evaluates performance using sensing efficiency, potential collision risk, and average energy consumption, together with an aggregate score. Sensing efficiency measures the proportion of the total sensing requirement fulfilled across all cells. Sensing beyond the requirement of one cell does not compensate for unmet demand in another. Potential collision risk depends on the distance associated with potential collisions along the planned routes. Average energy consumption measures the estimated energy required by each selected plan as a fraction of the corresponding UAV battery budget, averaged over all UAVs. The aggregate score combines the three metrics to assess sensing efficiency, potential collision risk, and energy consumption together. The individual metrics show whether improvements in one aspect come at a cost to another.

\subsubsection{Sensing efficiency}
Let $y_m$ denote the sensing contribution accumulated in cell $m$ over the entire mission horizon, counting flight and hovering slots equally under the assumptions in Section~\ref{sec:sensing_assumptions}, and let $T_m$ denote the corresponding requirement. Sensing efficiency is
\begin{equation}
\eta = \frac{\sum_{m\in\mathcal{M}}\min(y_m,T_m)}
{\sum_{m\in\mathcal{M}}T_m}.
\end{equation}
This capped ratio rewards fulfilled demand but does not give extra credit for oversensing a cell beyond its requirement.

\subsubsection{Potential collision risk}
Let $Y_{m,t}$ denote the number of UAVs occupying cell $m$ at time slot $t$. A potential collision occurs when $Y_{m,t}\geq 2$. The risk of potential collisions is assessed by examining both the number of potential collision events and the extent of flight affected by these events. To account for differences in total flight distance, the computational experiments quantify potential collision risk $R$ as the ratio of the flight distance associated with potential collisions to the total flight distance of the swarm. These events indicate potential collisions rather than actual physical collisions.

\subsubsection{Average energy consumption}
For UAV $n$, let $E_n^{\mathrm{u}}$ be the energy required by its selected plan and $E_n^{\mathrm{b}}$ be its battery capacity. The average normalized energy consumption across all UAVs is
\begin{equation}
\bar{E}=\frac{1}{|\mathcal{N}|}\sum_{n\in\mathcal{N}}\frac{E_n^{\mathrm{u}}}{E_n^{\mathrm{b}}}.
\end{equation}
Averaging over UAVs removes the direct effect of summing energy across different swarm sizes, but does not imply that mean energy use is independent of swarm size.

\subsubsection{Aggregate score}
\begin{figure}[pos=!t]
  \centering
  \includegraphics[width=0.8\linewidth]{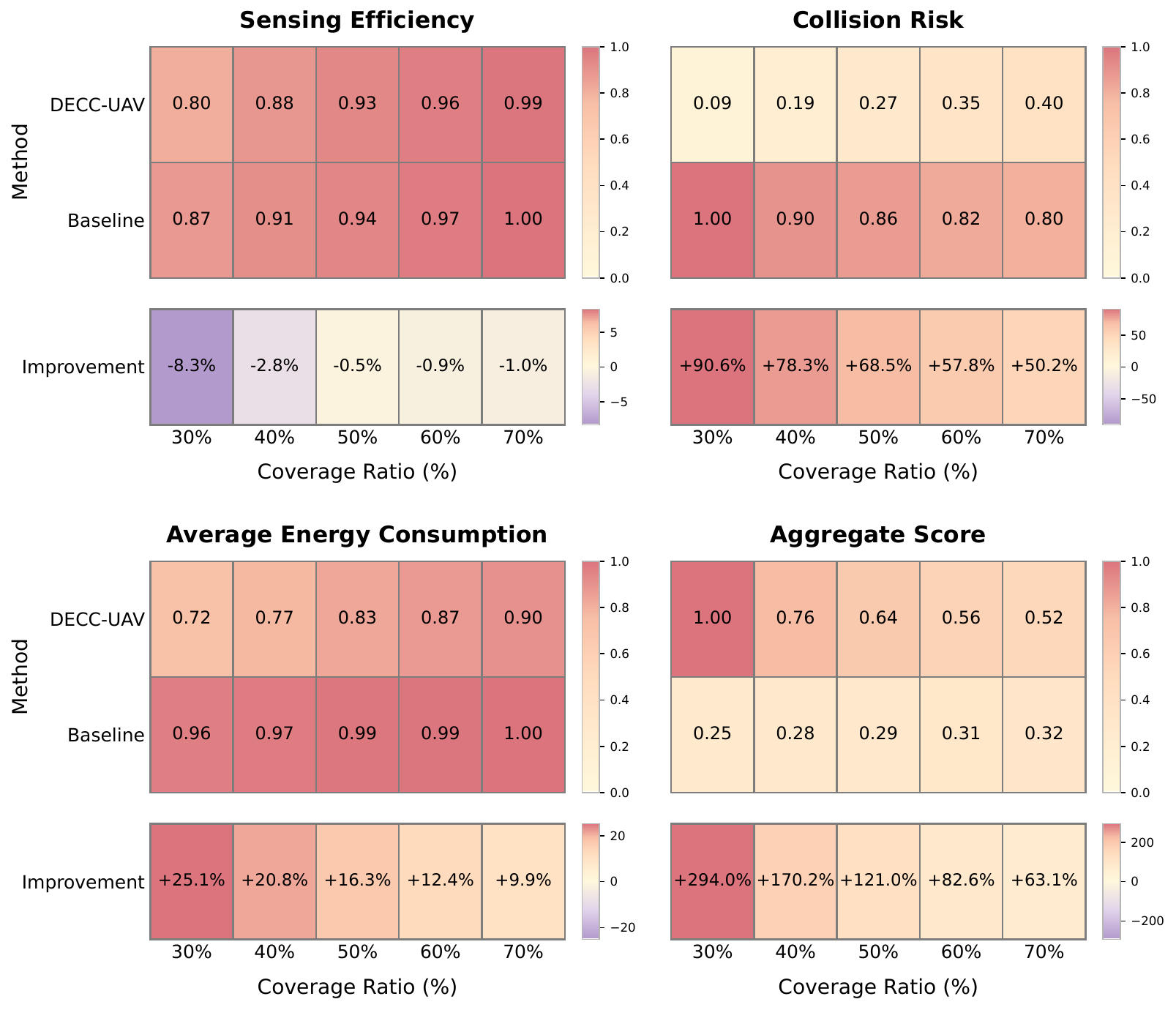}
  \caption{Planning results for 128 UAVs and 256 cells. The top panels show sensing efficiency and potential collision risk. The bottom panels show average energy consumption and the aggregate score. Within each panel, the first two rows give normalized values for \emph{DECC-UAV} and the baseline. The last row shows the relative improvement over the baseline at each coverage ratio.}
  \label{fig:overall_results}
\end{figure}

The aggregate score summarizes the overall performance of the three indicators after logarithmic normalization. It rewards higher sensing efficiency and penalizes higher average energy consumption and higher potential collision risk, so a larger value indicates a better balance among sensing utility, resource use, and safety.
For each metric, the normalization procedure adds one to each mean and takes the natural logarithm of the result. It then divides each transformed value by the largest transformed value across both methods and all coverage ratios. Let $\tilde{\eta}$, $\tilde{E}$, and $\tilde{R}$ denote the resulting normalized values of sensing efficiency, average energy consumption, and potential collision risk, respectively. The aggregate score is
\begin{equation}
S_{\mathrm{agg}} = \ln\!\left(
1 + \frac{\tilde{\eta}}
{(\tilde{E}+10^{-6})(\tilde{R}+10^{-6})}
\right).
\label{eq:comprehensive_score}
\end{equation}
The small constant in each factor of the denominator prevents division by zero. For display in Fig.~\ref{fig:overall_results}, scores are divided by the largest score across both methods and all coverage ratios.

\subsection{Planning Stage Results}
\label{sec:result}

Fig.~\ref{fig:overall_results} compares the plans before APF adjustment. In both rows of panels, the labels on the left identify the methods and their relative improvement. Positive values indicate lower potential collision risk, lower average energy consumption, or a higher aggregate score. Negative values indicate lower sensing efficiency.

The strongest effect of \emph{DECC-UAV} is on safety. Potential collision risk is reduced by 90.6\%, 78.3\%, 68.5\%, 57.8\%, and 50.2\% as the coverage ratio increases from 0.3 to 0.7, giving an average reduction of 69.1\%. As the coverage ratio increases, the same sensing demand is spread over more cells. The relative reduction in risk becomes smaller, but at a coverage ratio of 0.7, \emph{DECC-UAV} still halves the normalized potential collision risk.

\emph{DECC-UAV} also reduces average energy consumption by 25.1\%, 20.8\%, 16.3\%, 12.4\%, and 9.9\% across the same coverage ratios, with an average reduction of 16.9\%. This indicates that collision-aware plan selection does not simply trade safety for longer detours. The selected plans reduce both the risk of potential collisions and average energy consumption. The energy advantage is largest when active targets are sparse, where the baseline tends to send multiple UAVs through the same high-demand regions.

The safety and energy gains come with a measurable but limited sensing tradeoff. Sensing efficiency decreases by 8.3\% at 0.3 coverage, but the loss falls to 2.8\%, 0.5\%, 0.9\%, and 1.0\% for coverage ratios from 0.4 to 0.7. Averaged across all coverage ratios, the sensing efficiency reduction is 2.7\%. Discouraging simultaneous visits can leave some sensing demand unmet if no other UAV visits the cell at a different time.

The aggregate score is higher for \emph{DECC-UAV} at every coverage ratio. \emph{DECC-UAV} improves the score by 294.0\% at 0.3 coverage and remains 63.1\% higher at 0.7 coverage, with an average improvement of 146.2\%. Overall, the results indicate that incorporating collision awareness during the task allocation phase can significantly alleviate the burden on subsequent collision avoidance mechanisms while preserving most of the sensing utility.

\begin{figure}[pos=!t]
    \centering
    \includegraphics[width=\textwidth]{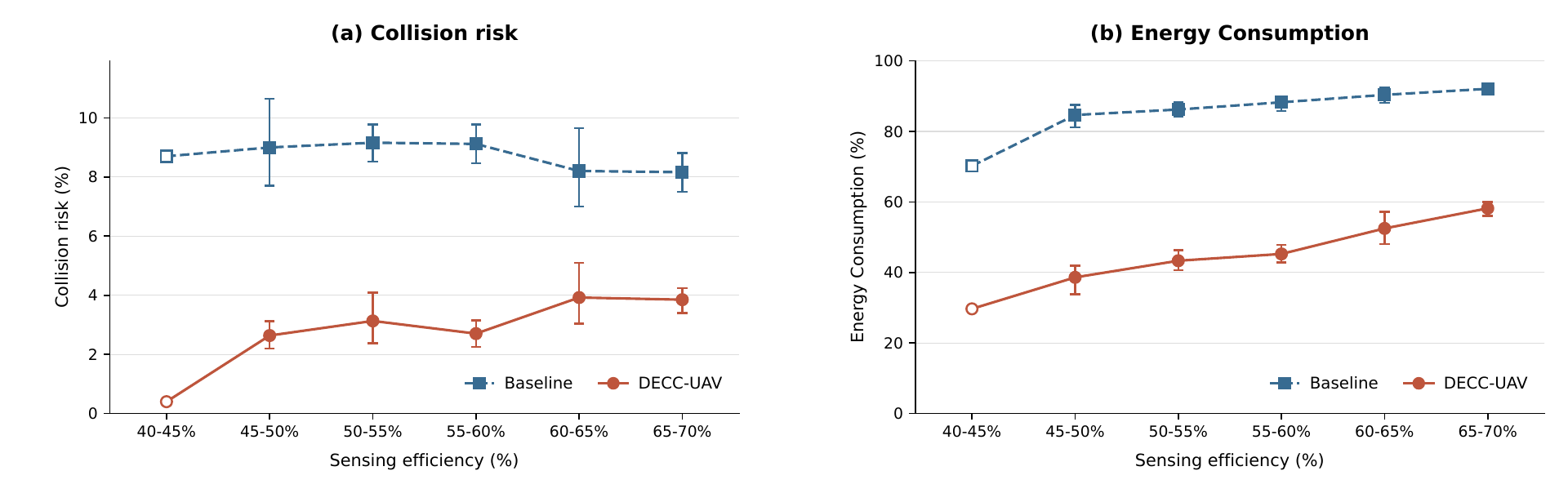}
    \caption{(a) Potential collision risk and (b) normalized energy consumption at matched sensing efficiency. Each map has equal weight. Error bars show 95\% confidence intervals from 20,000 paired bootstrap resamples of the maps in each interval. The open markers at 40\%--45\% represent just one map, so variation across maps cannot be estimated.}
    \label{fig:matched_sensing}
\end{figure}

To assess whether the safety and energy gains persist at similar sensing efficiencies, the analysis pairs results from the two methods for the same sensing target. Each pair differs in sensing efficiency by at most one percentage point. In Fig.~\ref{fig:matched_sensing}(a), across the five intervals from 45\% to 70\% sensing efficiency, the baseline mean potential collision risk ranges from approximately 8.16\% to 9.16\%, compared with 2.64\% to 3.92\% for \emph{DECC-UAV}. Within each interval, the baseline mean risk serves as the reference for calculating the relative reduction. Across the five intervals, \emph{DECC-UAV} reduces mean risk by 52.2\% to 70.7\%. For example, in the 45\%--50\% interval, mean risk decreases from approximately 9.00\% to 2.64\%, a 70.7\% reduction. In the 65\%--70\% interval, it decreases from approximately 8.16\% to 3.85\%, a 52.8\% reduction. Thus, mean potential collision risk is reduced by more than half in all five intervals.

Fig.~\ref{fig:matched_sensing}(b) shows a similar advantage in normalized energy consumption. From the 45\%--50\% interval to the 65\%--70\% interval, the baseline mean increases from approximately 84.66\% to 92.08\%, while the \emph{DECC-UAV} mean increases from 38.61\% to 58.18\%. The gap therefore narrows from 46.05 to 33.90 percentage points, corresponding to relative energy reductions of 54.4\% and 36.8\%, respectively. Across the five intervals, the relative reduction decreases as sensing efficiency increases, but \emph{DECC-UAV} retains lower mean energy consumption even in the highest interval.

\begin{figure}[pos=!t]
  \centering
  \includegraphics[width=.95\linewidth]{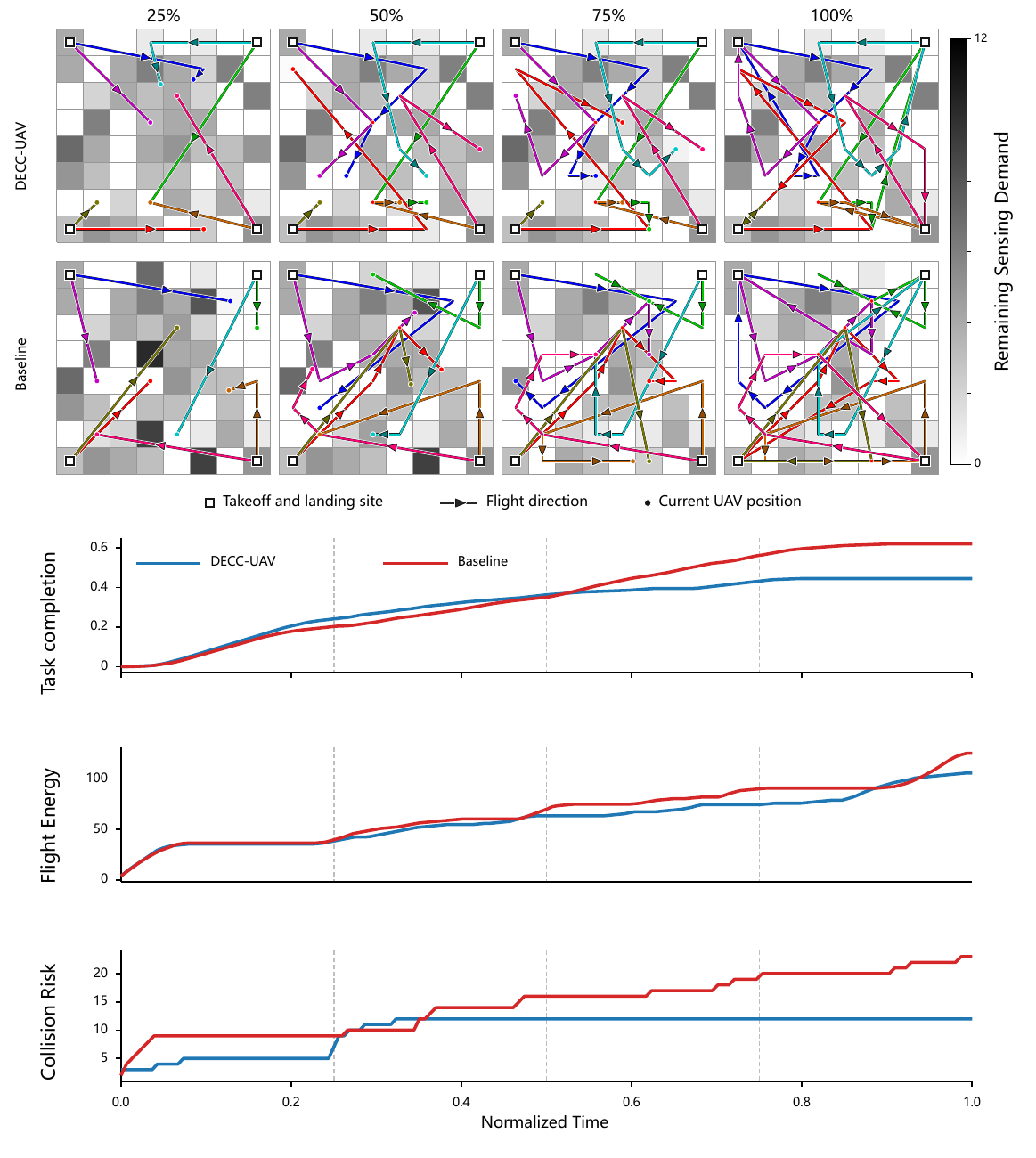}
\caption{Routes of eight UAVs at 25\%, 50\%, 75\%, and 100\% of the mission time. Colors distinguish UAVs. Darker cells indicate greater remaining sensing demand. The curves below compare task completion, flight energy, and collision risk over normalized mission time.}
  \label{fig:trajectory_comparison}
\end{figure}

To complement the quantitative comparison above, Fig.~\ref{fig:trajectory_comparison} shows representative routes selected by the two methods. The baseline trajectories contain more crossings and repeated movements between neighboring regions, whereas \emph{DECC-UAV} produces more spatially separated routes and keeps UAVs within compact operating regions, with fewer repeated transitions between contested cells. This visual pattern suggests less unnecessary travel and is consistent with the lower energy use in Fig.~\ref{fig:overall_results} and the shorter total flight distance measured in the outdoor deployment (Table~\ref{tab:outdoor_deployment_results}).

\subsection{Communication and Storage Costs}
\label{sec:communication_storage}

A separate paired experiment measures communication and storage costs during task allocation and execution for both methods. During execution, UAVs share position updates at 20\,Hz and exchange proposed movements with neighbours within 50\,m. Both methods use the same APF controller, with fixed priorities. The lower-priority UAV waits if a proposed movement would reduce the distance between UAVs below 25\,m. Communication is recorded throughout flight and hovering until all selected sensing actions and return flights are completed. Storage is reported separately for the candidate plan libraries and the UAV states and movement proposals retained during execution.

\begin{table}[pos=!t]
\centering
\caption{Communication and storage costs for one paired full-mission experiment.}
\label{tab:communication_storage}
\renewcommand{\arraystretch}{1.14}
\small
\setlength{\tabcolsep}{4pt}
\begin{tabular*}{\linewidth}{@{\extracolsep{\fill}}lrr@{}}
\hline
Metric & Baseline & \emph{DECC-UAV} \\
\hline
Task allocation communication (MB) & 0.512 & 3.141 \\
Execution communication (MB) & 187.004 & 156.526 \\
\textbf{Total communication (MB)}
& \textbf{187.516} & \textbf{159.666} \\
\hline
Candidate plan library (MB) & 0.273 & 0.887 \\
Peak execution cache (kB) & 12.348 & 9.996 \\
\hline
\end{tabular*}

\par\smallskip
\parbox{\columnwidth}{\footnotesize
Communication totals count the application data in each broadcast once and exclude network headers. The peak execution cache includes UAV states and proposed movements. MB and kB are decimal units.}
\end{table}

Table~\ref{tab:communication_storage} presents the results for the paired run. Under both methods, the UAVs completed a combined 3072 minutes of planned hovering and stayed at least 25\,m apart during execution. \emph{DECC-UAV} required more communication during task allocation: 3.141\,MB compared with 0.512\,MB for the baseline. During execution, \emph{DECC-UAV} transmitted 156.526\,MB compared with 187.004\,MB for the baseline, a reduction of 16.30\%. Compared with the baseline, UAVs using \emph{DECC-UAV} spent less time in the air and therefore sent fewer position updates at 20\,Hz. They also sent fewer movement proposals to nearby UAVs. Each proposal and each revision after waiting requires a separate transmission. The 30.48\,MB saved during execution exceeded the additional 2.63\,MB required for task allocation, reducing total communication by 14.85\% in this paired run.

The candidate plan library required 0.887\,MB for \emph{DECC-UAV} and 0.273\,MB for the baseline. The peak execution cache required 9.996\,kB and 12.348\,kB, respectively.

\subsection{Evaluation under Deployment Constraints}
\label{sec:deployment}

Planning-stage risk reduction must remain compatible with collision avoidance during execution. The experiment therefore compares the routes selected by each method before and after adjustment by the same APF controller from Qin et al.~\cite{qin2024m}.

\begin{figure}[pos=!t]
\centering
\begin{subfigure}[t]{.49\linewidth}
  \centering
  \includegraphics[width=\linewidth]{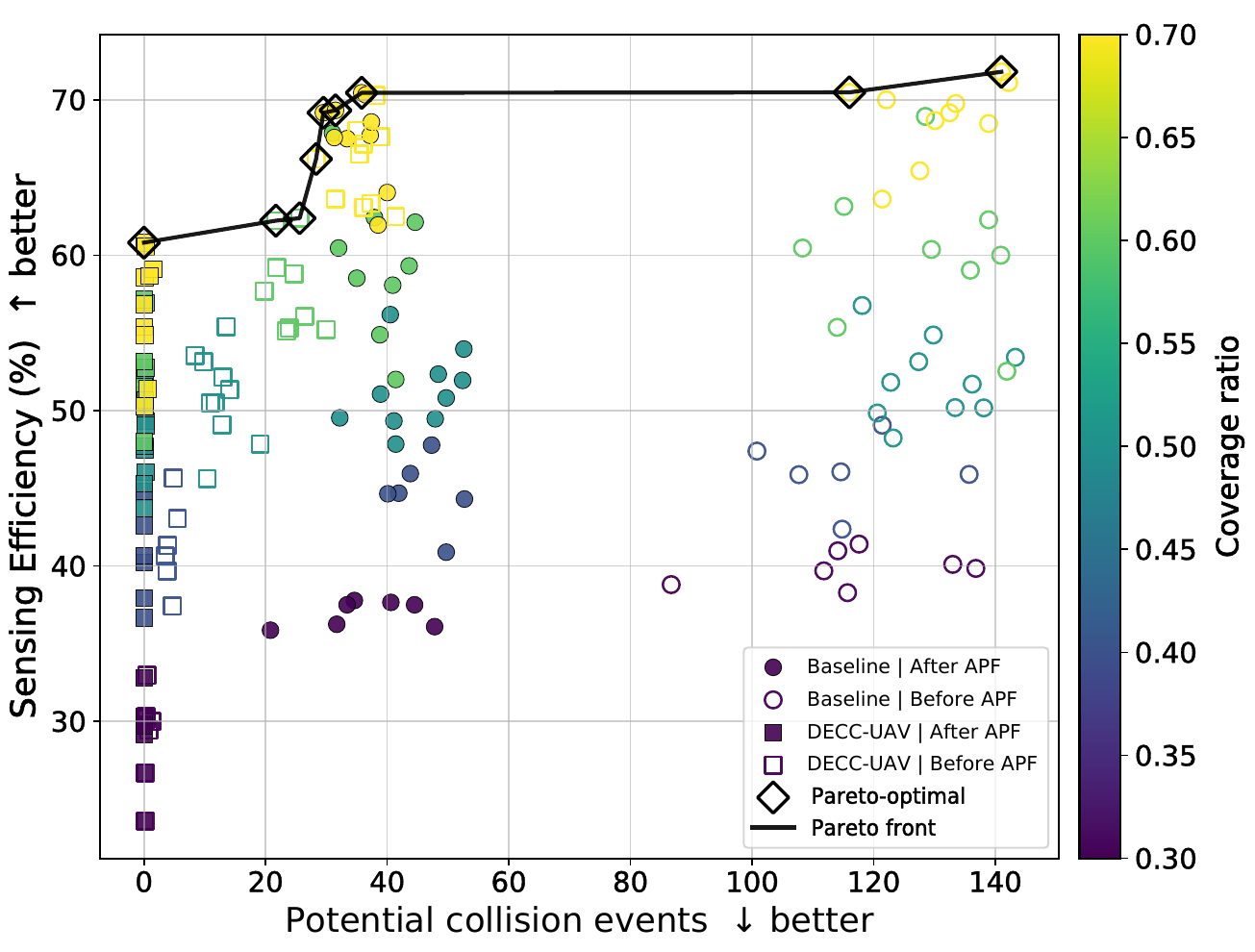}
  \caption{Potential collision events versus sensing efficiency.}\label{fig:collision_sensing}
\end{subfigure}\hfill%
\begin{subfigure}[t]{.49\linewidth}
  \centering
  \includegraphics[width=\linewidth]{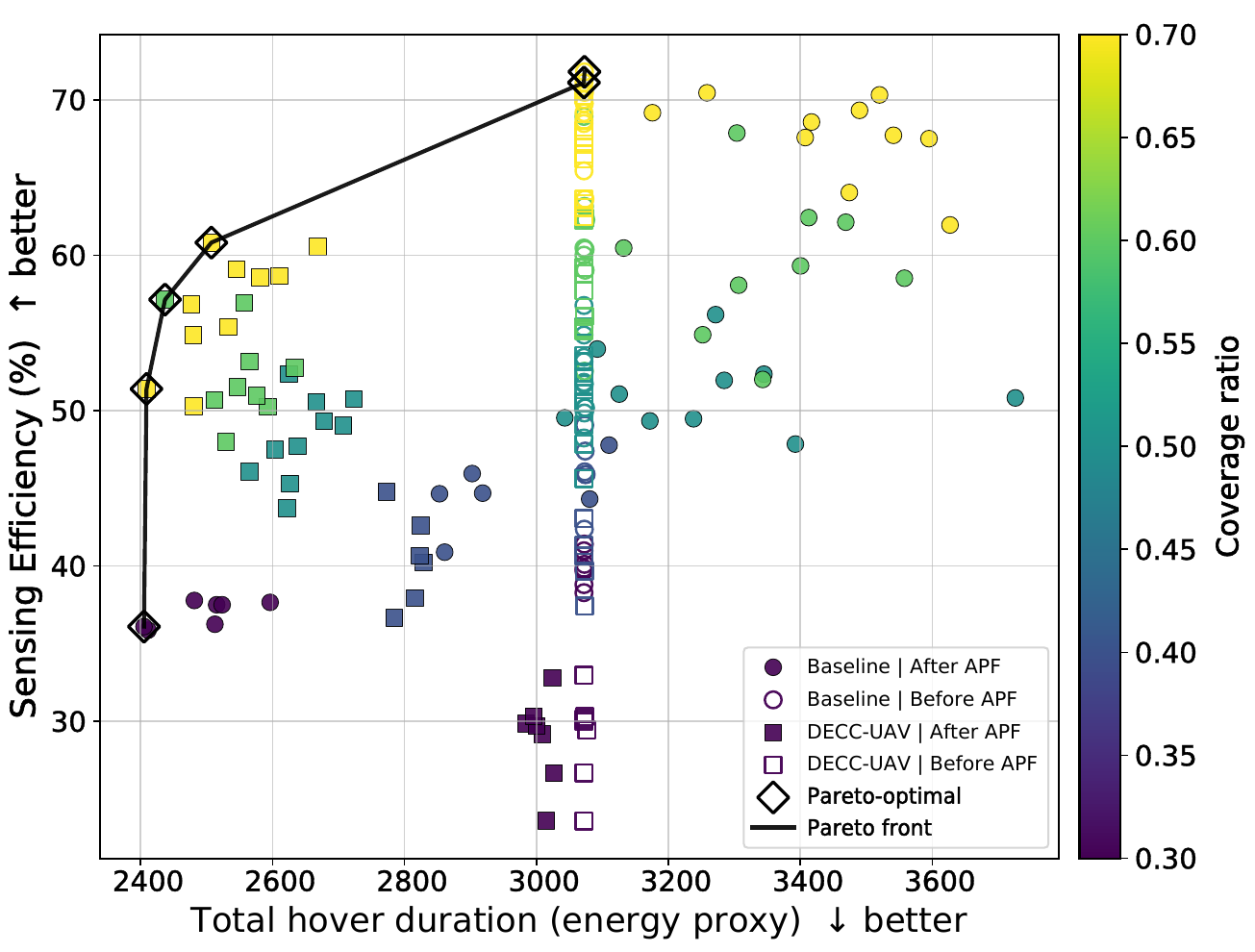}
  \caption{Total hover duration versus sensing efficiency.}\label{fig:energy_sensing}
\end{subfigure}\par\medskip
\begin{subfigure}[t]{.62\linewidth}
  \centering
  \includegraphics[width=\linewidth]{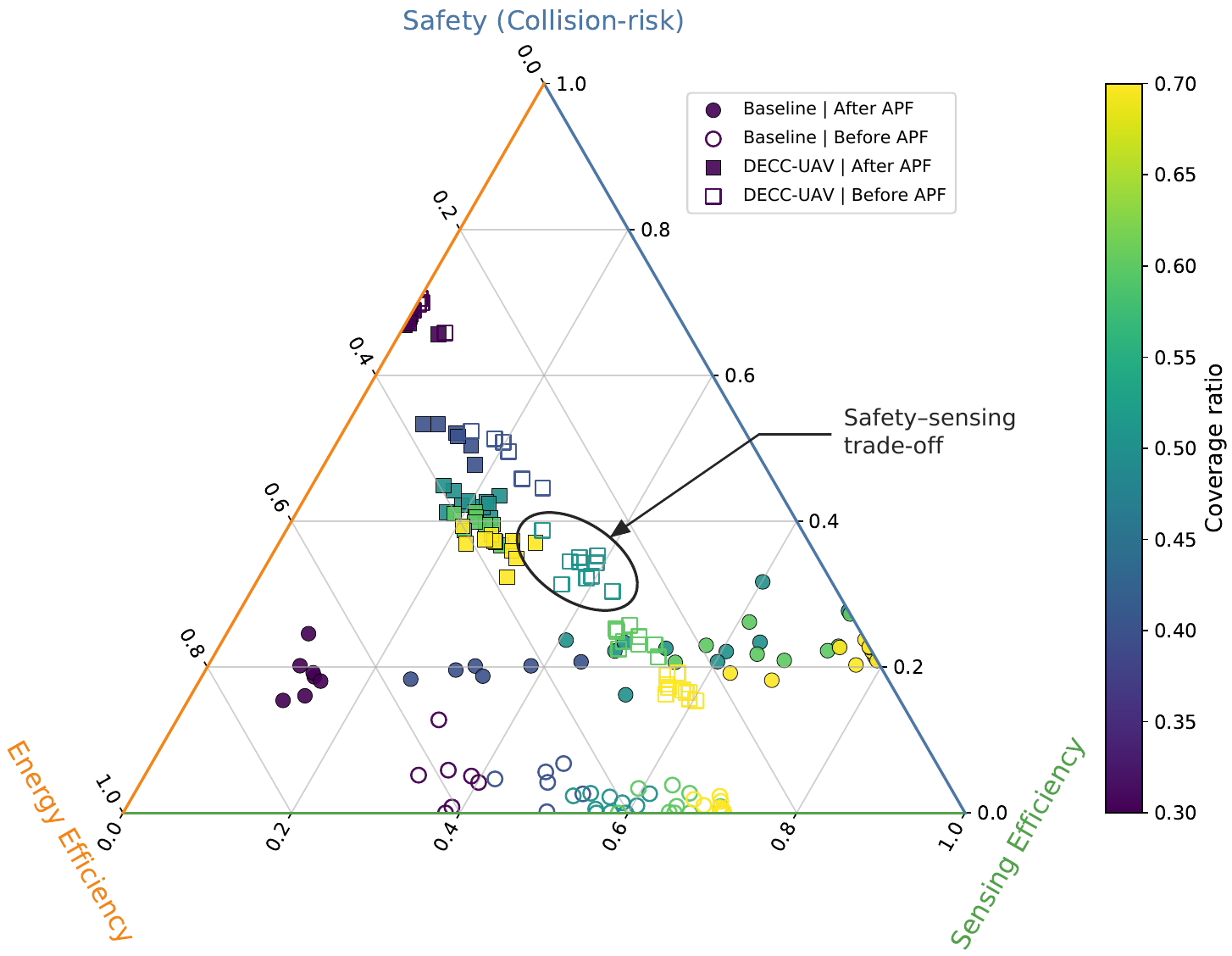}
  \caption{Relative contributions of safety, energy efficiency, and sensing efficiency.}\label{fig:ternary_deployment}
\end{subfigure}
\caption{Performance before and after APF adjustment. Open and filled markers show results before and after adjustment, respectively. Color indicates the coverage ratio. Diamonds in (a) and (b) mark nondominated results. The ellipse in (c) highlights the safety--sensing trade-off for \emph{DECC-UAV} at a coverage ratio of 0.5 before APF adjustment.}
\label{fig:deployment_tradeoffs}
\end{figure}

The selected plans are evaluated in two stages. In Fig.~\ref{fig:deployment_tradeoffs}, open markers (\emph{Before APF}) show the trajectories selected during task allocation. Filled markers (\emph{After APF}) show the same trajectories after APF adjustment.

Fig.~\ref{fig:deployment_tradeoffs}(a) compares sensing efficiency with the number of potential collision events. Panel (b) compares sensing efficiency with total hover duration. A diamond marks a result if no other plotted result improves one metric without worsening the other. Before APF adjustment, the baseline averaged 125.3 potential collision events per run and \emph{DECC-UAV} averaged 17.36. Applying APF reduced the baseline mean to 39.8 (68.3\%) and the \emph{DECC-UAV} mean to 0.13 (99.2\%). Both reductions use the corresponding value before adjustment as the reference.

The effect on sensing and energy is also different. Total hover duration serves as a proxy for energy consumption. For the baseline, APF reduces sensing efficiency from 54.92\% to 53.61\% and increases total hover duration by 2.7\%. For \emph{DECC-UAV}, sensing efficiency falls from 50.96\% to 46.79\% and total hover duration decreases by 12.7\%. The plans selected by \emph{DECC-UAV} already contain fewer potential collisions before adjustment.

The ternary plot in Fig.~\ref{fig:deployment_tradeoffs}(c) complements panels (a) and (b). Points closer to a vertex have a larger share of the corresponding normalized metric. As highlighted by the ellipse, at a task area coverage ratio of around $0.5$, the original plans generated by \emph{DECC-UAV} achieve a balance among flight safety, sensing efficiency, and energy efficiency even before APF adjustment. This result highlights the advantage of incorporating collision awareness directly into task allocation. \emph{DECC-UAV} can reduce potential collisions while maintaining sensing efficiency and limiting energy consumption, thereby reducing the need for subsequent collision avoidance maneuvers. Panels (a) and (b) give the corresponding values in the original units.

\subsection{External Validity of the Outdoor Field Trial}
\label{sec:outdoor}

\begin{figure}[pos=!t]
    \centering
    \includegraphics[width=\textwidth]{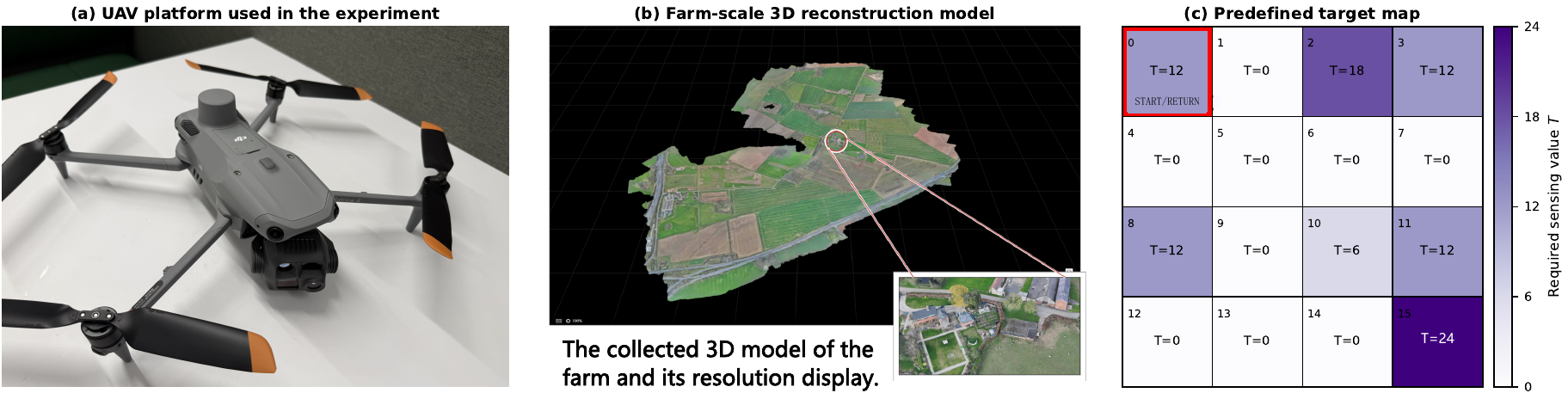}
    \caption{Outdoor deployment setup for the field experiment. (a) DJI Matrice 4T UAV. (b) 3D reconstruction of the farm with a close-up of the test site. (c) The $4\times4$ demand map. Each cell represents a $100\,\mathrm{m}\times100\,\mathrm{m}$ sensing region. Darker cells indicate higher sensing demand $T_m$. The upper-left cell marked \emph{Start/Return} is the departure and return area.}
    \label{fig:outdoor_deployment_setup}
\end{figure}

\begin{figure}[pos=!t]
  \centering
  \includegraphics[width=\linewidth]{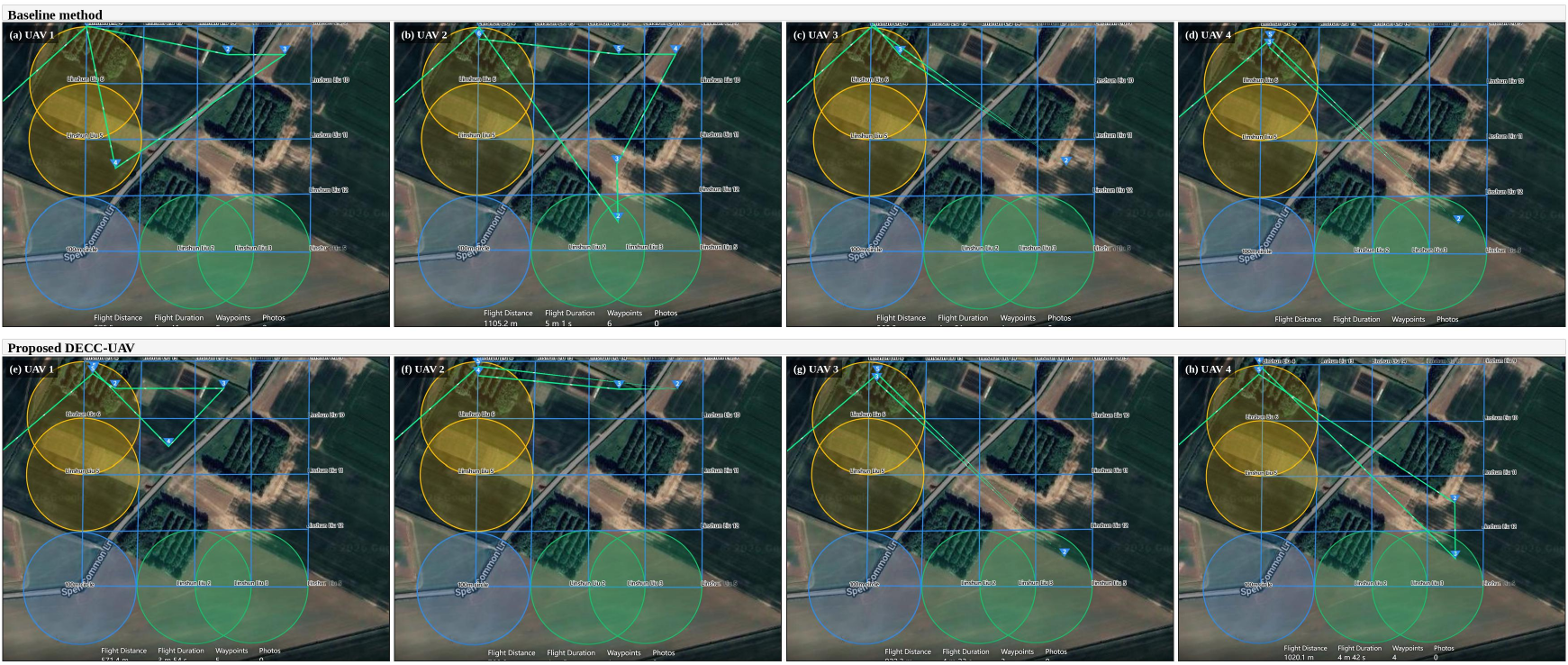}
  \caption{Outdoor UAV waypoint routes for the baseline (top row) and \emph{DECC-UAV} (bottom row). Columns show UAVs 1--4 from left to right. Green lines show the planned routes on the same $4\times4$ grid as in Fig.~\ref{fig:outdoor_deployment_setup}(c).}
  \label{fig:outdoor_path}
\end{figure}

An outdoor trial on farmland tested whether UAVs could fly the selected plans in practice. This small-scale trial focused on converting the output of \emph{DECC-UAV} into executable waypoint routes and assessing their performance using flight records. Figures~\ref{fig:outdoor_deployment_setup} and~\ref{fig:outdoor_path} show the outdoor setup and the planned waypoint routes, respectively.

\textbf{Field environment and UAV platform.} The outdoor deployment was conducted at the Nigel Bertram Visitor Centre, a farmland site at the University of Leeds. The overall site covers approximately $3.19$\,km$^2$, from which a square sensing area was defined for the UAV mission. To remain consistent with the grid abstraction used in the controlled evaluation, this area was discretized into a $4\times4$ grid map, where each cell had a side length of 100\,m and represented one physical sensing region. The routes were executed by four DJI Matrice 4T UAVs. Flight altitude was set in the waypoint mission and recorded by DJI FlightHub 2 together with GPS tracks, speed, battery records, mission duration, aerial images, and wind information for post-flight analysis.

\textbf{Deployment pipeline.}
The field trial used a target map from the computational experiments, chosen for its suitable spatial distribution of sensing demand and the clear performance differences between the two methods. The baseline and \emph{DECC-UAV} each selected plans for the same target on the corresponding $4\times4$ field grid. Each selected route was entered into DJI FlightHub 2 as a sequence of geographical waypoints covering takeoff, transitions, sensing, and return. Flight speed, altitude, camera angle, hovering duration, and sensing interval were configured according to the plan to create an executable flight and sensing mission. The missions were dispatched to the UAVs, and the resulting flight records and sensing data were exported for comparison between the two methods.

\textbf{Execution and collision assessment.} The four UAVs executed their predefined plans simultaneously in the outdoor experiments. Potential collision events were evaluated from the actual GPS trajectories and their recorded timestamps, rather than from the planned routes alone. The timestamps were used to compare UAV positions at corresponding times. No APF trajectory adjustment was applied in the outdoor experiments. Instead, the DJI UAVs used their onboard obstacle sensing and avoidance functions, which can automatically slow down or adjust the flight path when nearby UAVs or obstacles are detected. The outdoor results therefore reflect the selected plans executed with onboard avoidance, not the APF adjustments evaluated in Section~\ref{sec:deployment}.

\begin{table}[pos=!t]
\centering
\caption{Outdoor performance of the baseline and \emph{DECC-UAV}. Battery use is the drop in battery level in percentage points (pp). Panel A sums these drops across the four UAVs.}
\label{tab:outdoor_deployment_results}
\renewcommand{\arraystretch}{1.10}

\small
\begin{tabular*}{\linewidth}{@{\extracolsep{\fill}}lcc@{}}
\hline
\multicolumn{3}{c}{\textbf{Panel A: Overall deployment performance}} \\
\hline
\textbf{Metric} & \textbf{Baseline} & \textbf{DECC-UAV} \\
\hline
Sensing efficiency (\%) & 91.66 & 88.08 \\
Potential collision events & 15 & 10 \\
Total flight distance (m) & 3863.9 & 3223.6 \\
Total battery use (percentage points) & 48 & 46 \\
\hline
\end{tabular*}

\vspace{4mm}

\setlength{\tabcolsep}{3pt}
\begin{tabular*}{\linewidth}{@{\extracolsep{\fill}}lcccc@{}}
\multicolumn{5}{c}{\textbf{Panel B: Flight distance and battery use per UAV}} \\
\hline
\multirow{2}{*}{\textbf{UAV}}
& \multicolumn{2}{c}{\textbf{Baseline}}
& \multicolumn{2}{c}{\textbf{DECC-UAV}} \\
\cline{2-5}
& \shortstack{\textbf{Distance}\\\textbf{(m)}}
& \shortstack{\textbf{Battery use}\\\textbf{(pp)}}
& \shortstack{\textbf{Distance}\\\textbf{(m)}}
& \shortstack{\textbf{Battery use}\\\textbf{(pp)}} \\
\hline
UAV 1 & 975.5 & 12 & 571.4 & 10 \\
UAV 2 & 1105.2 & 13 & 709.8 & 11 \\
UAV 3 & 860.9 & 11 & 922.3 & 12 \\
UAV 4 & 922.3 & 12 & 1020.1 & 13 \\
\hline
Total & 3863.9 & 48 & 3223.6 & 46 \\
\hline
\end{tabular*}

\end{table}

\textbf{Field deployment results.} Table~\ref{tab:outdoor_deployment_results} summarizes the physical deployment records. \emph{DECC-UAV} reduces potential collision events from 15 to 10, corresponding to a 33.3\% reduction. It also decreases the total flight distance from 3863.9\,m to 3223.6\,m, a 16.6\% reduction. The four UAVs therefore flew a shorter total distance and recorded fewer potential collisions with \emph{DECC-UAV}.

The sum of the four drops in battery level was 48 percentage points for the baseline and 46 for \emph{DECC-UAV}. Sensing efficiency decreased from 91.66\% to 88.08\%. As in the computational experiments, discouraging simultaneous UAV occupancy can leave some sensing demand unmet. In this field trial, \emph{DECC-UAV} reduced potential collisions at the cost of a small decrease in sensing efficiency.

\section{Conclusion and Future Work}

This paper investigates how collision awareness can be incorporated into decentralized multi-UAV task allocation to complement collision avoidance during execution. The proposed method, \emph{DECC-UAV}, represents each candidate plan by recording where and when the UAV flies between sensing sites or hovers. By aggregating these occupancy records during decentralized coordination, UAVs can identify simultaneous use of the same area without sharing full candidate plan libraries. The task allocation process can therefore reduce redundant sensing and the risk of collisions while respecting sensing requirements and energy constraints.

Accounting for collision risk during task allocation improves safety and resource efficiency while preserving most sensing performance. In the setting with 256 cells and 128 UAVs, \emph{DECC-UAV} reduces potential collision risk by 50.2\% to 90.6\%, with an average reduction of 69.1\%. Average energy use decreases by 16.9\%, while the average sensing efficiency loss is limited to 2.7\%. With the same artificial potential field (APF) controller, the mean number of potential collision events falls from 17.36 to 0.13 for \emph{DECC-UAV} and from 125.3 to 39.8 for the baseline. Task allocation reduces potential collision risk before takeoff. APF adjusts the routes during flight to address the remaining potential collisions. In the evaluated setting, fewer potential collisions remain after APF adjustment with \emph{DECC-UAV} than with the baseline.

An outdoor trial with four UAVs tested the external validity of the findings. In this trial, \emph{DECC-UAV} reduces potential collision events by 33.3\% and total flight distance by 16.6\%. Sensing efficiency falls from 91.66\% to 88.08\%. The use of commercial UAVs and mission management tools, together with detailed flight and sensing records, supports the practical applicability of the proposed deployment process.

Future work will extend the current two-dimensional, discrete-time representation to include altitude, continuous motion, localization uncertainty, and environmental disturbances. Hard collision constraints will also be compared with the current soft risk formulation to determine when they remain feasible under dense sensing requirements. Finally, the outdoor deployment pipeline will be evaluated with more UAVs and heterogeneous platforms, while communication cost, resilience to failures, and repeatability across operating environments will be studied quantitatively.

\section*{Data availability}

The source code and experimental data used in this study
are publicly available at
\url{https://github.com/canger007/DECC-UAV-Dataset}.

\section*{Acknowledgements}

This work is supported by a UKRI Future Leaders Fellowship
(UKRI3495): ``\emph{Smart City Commons of Trustworthy
Distributed Intelligence - ARTIO 2.0}''.

\FloatBarrier
\appendix
\counterwithin{equation}{section}
\counterwithin{figure}{section}
\counterwithin{table}{section}
\section{Energy Consumption Model} \label{appendix:energy}
For each candidate plan, the UAV estimates the energy required by its sequence of flight transitions and hovering intervals. The power values for flight and hovering are obtained from the UAV power consumption model using platform parameters such as mass, propeller diameter, and battery capacity~\cite{stolaroff2018energy}. The plan energy cost $E_n(p)$ is
\begin{equation}\label{eq:energy_cal}
E_n(p) = P^{\mathrm{f}}_n \, \tau^{\mathrm{f}}_n(p)
        + P^{\mathrm{h}}_n \, \tau^{\mathrm{h}}_n(p),
\end{equation}
where $P^{\mathrm{f}}_n$ and $P^{\mathrm{h}}_n$ denote flight and hovering power, and $\tau^{\mathrm{f}}_n(p)$ and $\tau^{\mathrm{h}}_n(p)$ denote the total flight and hovering time of plan $p$.

For a route $\mathcal{R}_n^p=\langle m_1,m_2,\dots,m_L\rangle$, the flight time $\tau^{\mathrm{f}}_n(p)$ is
\begin{equation}
\tau^{\mathrm{f}}_n(p) = \sum_{i=1}^{L-1} \frac{d(m_i, m_{i+1})}{v_n},
\end{equation}
where $d(m_i,m_{i+1})$ is the travel distance between consecutive cells and $v_n$ is the nominal ground speed.

The hovering time $\tau_{n,m}^{\mathrm{h}}(p)$ allocated to cell $m$ is
\begin{equation}
\tau_{n,m}^{\mathrm{h}}(p)=\alpha T_m,
\end{equation}
where $\alpha$ converts one unit of sensing demand into hovering duration. The total hovering time $\tau^{\mathrm{h}}_n(p)$ is
\begin{equation}
\tau^{\mathrm{h}}_n(p) = \sum_{m \in \mathcal{R}_n^p} \tau_{n,m}^{\mathrm{h}}(p).
\end{equation}
A plan is energy feasible only if $E_n(p)\leq E_n^{\mathrm{b}}$.

\section{Collective Learning Based Plan Selection} \label{appendix:epos}
After candidate plan generation, each UAV acts as an EPOS agent and locally maintains a plan library $\mathcal{P}_n$. Each plan $p\in\mathcal{P}_n$ contains an occupancy matrix $b_{n,m,t}(p)$ and an energy cost $E_n(p)$. For a selected plan combination $\{p_n\}_{n\in\mathcal{N}}$, the aggregate occupancy $Y_{m,t}$ is
\begin{equation}\label{eq:aggregated_occupancy}
Y_{m,t}=\sum_{n\in\mathcal{N}} b_{n,m,t}(p_n).
\end{equation}

The sensing mismatch cost $f(Y)$ is
\begin{equation}\label{eq:global_cost}
f(Y)=
\sum_{m\in\mathcal{M}}\sum_{t\in\mathcal{T}}
\left(Y_{m,t}-T_{m,t}\right)^2,
\end{equation}
where the binary target $T_{m,t}\in\{0,1\}$ makes repeated cell time occupancy increase the same mismatch cost. Thus, sensing target matching and collision-aware coordination are optimized through $f(Y)$ alone.

The decentralized selection problem is therefore written as
\begin{equation}\label{eq:decentralized_selection_objective}
\min_{\{p_n\in\mathcal{P}_n\}} f(Y),
\end{equation}
where only energy feasible plans are included in $\mathcal{P}_n$. UAV $n$ evaluates each feasible candidate plan using the shared mismatch cost:
\begin{equation}
\label{eq:epos_local_selection}
\tilde{p}_n^{(j)} =
\arg\min_{p\in\mathcal{P}_n}
f\!\left(\tilde{Y}_n^{(j)}+\Delta b_n(p)\right),
\end{equation}
where $j$ is the EPOS iteration index, $\tilde{Y}_n^{(j)}$ is the tentative aggregate response available to UAV $n$, and $\Delta b_n(p)$ is the aggregate change caused by selecting candidate plan $p$. Energy awareness is enforced by retaining only plans that satisfy the battery budget.

Coordination is performed over a logical tree. During the bottom up phase, UAVs send aggregated branch responses to their parents rather than exposing full plan libraries. Agents exchange aggregate occupancy information while retaining full candidate plan libraries locally. This limits direct disclosure but does not establish a formal privacy guarantee. During the top down phase, approval or rejection decisions propagate back through the tree, and each UAV either updates to its tentative plan or keeps its previous selection. This process repeats for at most $I$ iterations or until plan selections stabilize.

The final output is the selected plan set $\{p_n^{*}\}_{n\in\mathcal{N}}$ and the corresponding aggregate occupancy matrix $Y^*_{m,t}$, where
\begin{equation}\label{eq:selected_aggregated_occupancy}
Y^{*}_{m,t}=\sum_{n\in\mathcal{N}} b_{n,m,t}(p_n^{*}).
\end{equation}
Together, they define an energy- and collision-aware sensing strategy. Since simultaneous occupancy exceeds the binary target, collision prone plan combinations are discouraged directly by the mismatch objective before reactive avoidance is needed during execution.

\section{Coordination Behavior Diagnostics}
\label{appendix:coordination_behavior}

This appendix reports detailed collision type diagnostics that complement the quantitative findings in Section~\ref{sec:result}.

\begin{figure}[pos=!htbp]
    \centering
    \includegraphics[width=.4\linewidth]{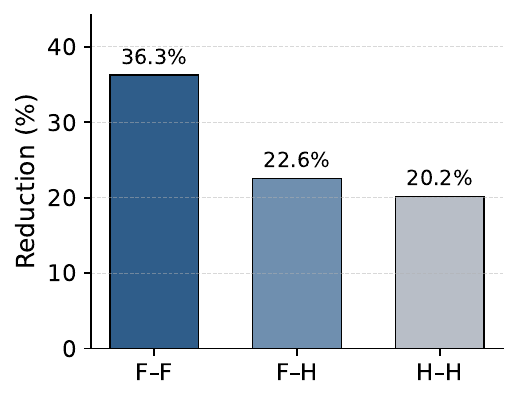}
    \caption{The aggregate reduction magnitude achieved by \emph{DECC-UAV} relative to the baseline.}
    \label{fig:appendix_collision_type_reduction}
\end{figure}

\begin{figure}[pos=!htbp]
    \centering
    \includegraphics[width=\linewidth]{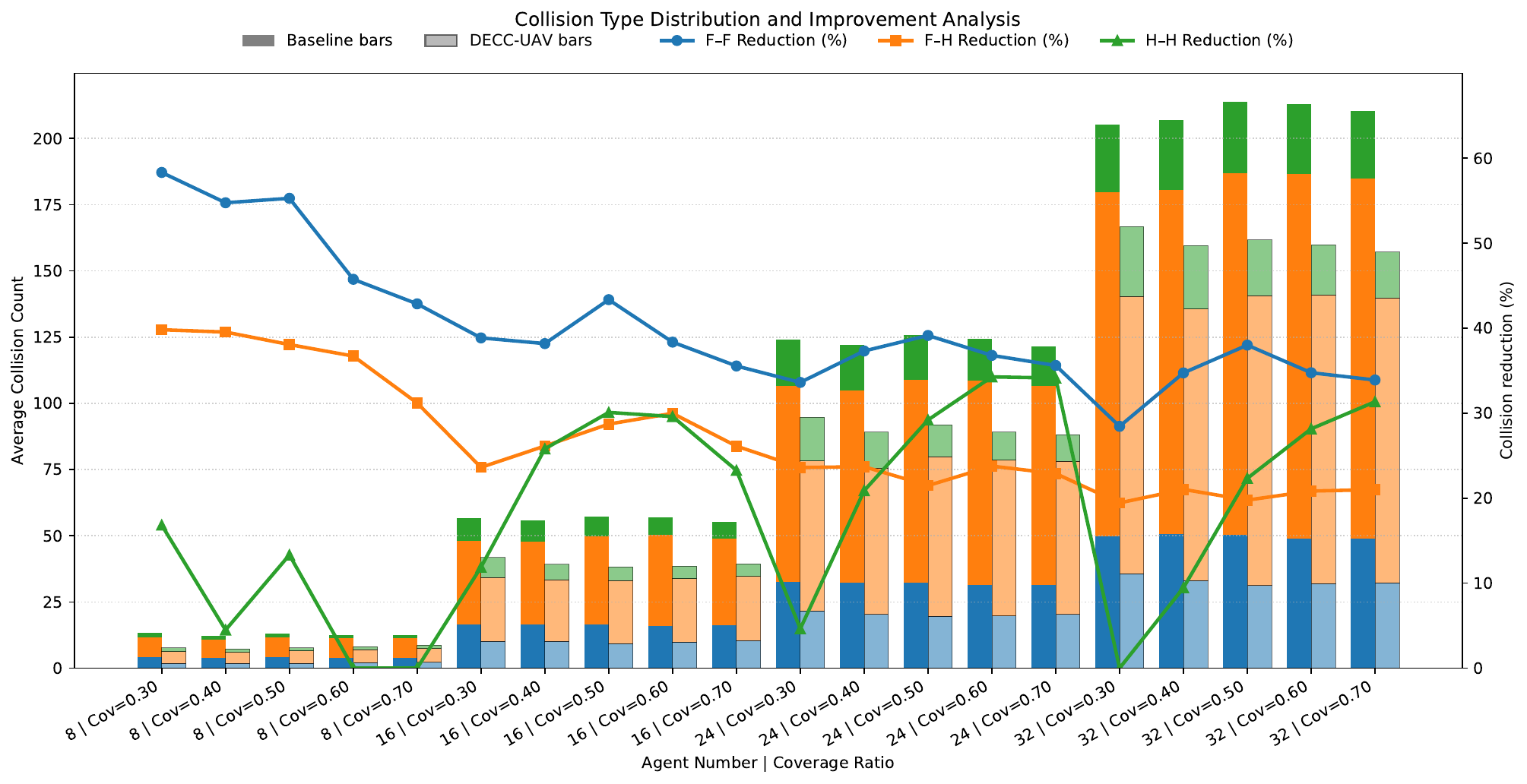}
    \caption{Collision type diagnostics for potential flight--flight (F--F), flight--hover (F--H), and hover--hover (H--H) collisions. It reports the average source counts and reduction rates across agent numbers and coverage ratios.}
    \label{fig:appendix_collision_type_source}
\end{figure}

Fig.~\ref{fig:appendix_collision_type_source} presents the detailed results for three types of potential collisions across different UAV numbers and coverage ratios. For each setting, the bars compare the average numbers of potential collisions under the baseline and \emph{DECC-UAV}, while the lines report the corresponding reduction percentages. Increasing the number of UAVs within the same area creates more opportunities for simultaneous occupancy, consistent with the higher potential collision counts in the figure. With the total sensing requirement fixed, a lower coverage ratio concentrates demand in fewer cells and increases competition for the same sensing locations, whereas a higher ratio spreads demand over more cells and changes the required flight routes. These changes affect potential collisions during both flight and hovering.

Fig.~\ref{fig:appendix_collision_type_reduction} summarizes Fig.~\ref{fig:appendix_collision_type_source} by aggregating the results across all settings. Potential collisions are divided into three types. Potential F--F collisions occur when multiple UAVs fly through the same cell during the same time slot, potential F--H collisions occur when a flying UAV crosses a cell occupied by a hovering UAV, and potential H--H collisions occur when multiple UAVs hover over the same cell at the same time. The aggregate reductions are 36.3\% for potential F--F collisions, 22.6\% for potential F--H collisions, and 20.2\% for potential H--H collisions. The largest aggregate reduction is therefore observed for potential F--F collisions, which are the most directly related to route level airspace safety.

The F--F reduction is produced by the spatio-temporal occupancy representation, which makes simultaneous flight transitions through the same cell at the same time increase the mismatch objective. The F--H reduction indicates that flight transitions and hovering states are being coordinated jointly rather than treated as separate route and sensing decisions. The H--H reduction is smaller because potential collisions during hovering are closely tied to sensing demand: when many UAVs are attracted to the same high demand cells, separating all hovering actions would reduce sensing efficiency. The objective penalizes simultaneous occupancy. The selected plans can still contain potential collisions.

\end{document}